\newcommand{\cmark}{\ding{51}} 

\newcommand{\xmark}{\ding{55}} 
\documentclass[sigconf,screen]{acmart}

\usepackage{pifont}
\usepackage{footmisc}
\usepackage[table]{xcolor}
\definecolor{rowred}{RGB}{244, 199, 165}    
\definecolor{rowyellow}{RGB}{250, 233, 175} 
\definecolor{rowgreen}{RGB}{183, 214, 228}     
\AtBeginDocument{%
  }

\copyrightyear{2027}
\acmYear{2027}
\setcopyright{cc}
\setcctype{by}
\acmConference[CHI '27]{Proceedings of the 2027 CHI Conference on Human Factors in Computing Systems}{May 10--14, 2027}{Pittsburgh, PA, USA}
\acmBooktitle{Proceedings of the 2027 CHI Conference on Human Factors in Computing Systems (CHI '27), May 10--14, 2027, Pittsburgh, PA, USA}
\acmDOI{10.1145/3856830.3876046}
\acmISBN{979-8-4007-3071-9/2027/05}

\usepackage{booktabs}
\usepackage{pifont}
\usepackage{tikz}
\usepackage[table]{xcolor} 
\usepackage[utf8]{inputenc}
\usepackage{booktabs}
\usepackage{tabularx}
\usepackage{xltabular}
\usepackage{enumitem}
\usepackage{ragged2e}
\usepackage{threeparttable}  
\begin{document}
\title{Exploring Teens' Reflection in/on At-Home Play of Commercial Games}


\author{Nisha Devasia}
\affiliation{%
  \institution{University of Washington}
  \city{Seattle}
  \state{Washington}
  \country{USA}}
\email{ndevasia@uw.edu}

\author{Emilia Russo-Giometti}
\affiliation{%
  \institution{University of Washington}
  \city{Seattle}
  \state{Washington}
  \country{USA}
}
\email{emrusso@uw.edu}

\author{Zefan Sramek}
\affiliation{%
 \institution{University of Tokyo}
 \city{Bunkyo-ku}
 \state{Tokyo}
 \country{Japan}}
\email{zefans@iis-lab.org}

\author{Julie Kientz}
\affiliation{%
  \institution{University of Washington}
  \city{Seattle}
  \state{Washington}
  \country{USA}}
\email{jkientz@uw.edu}

\author{Roger Vilardaga Viera}
\affiliation{%
  \institution{Wake Forest University}
  \city{Winston-Salem}
  \state{North Carolina}
  \country{USA}}
\email{Roger.Vilardaga@wfusm.edu}

\author{Koji Yatani}
\affiliation{%
  \institution{University of Tokyo}
  \city{Bunkyo-ku}
  \state{Tokyo}
  \country{Japan}}
\email{koji@iis-lab.org}

\renewcommand{\shortauthors}{Devasia et al.}

\begin{abstract}
  Video games have become a significant part of adolescents' lived experiences worldwide and the ability to reflect on them as a medium is crucial. However, reflecting on games is primarily studied in pedagogical settings, despite the bulk of adolescents' gameplay occurring at home with commercial games. In this work, we explored how adolescents reflected in/on commercially-available single-player games. We used the SAVEstate method, a protocol for studying reflection in/on digital games, to collect 2325 in-game annotations and 88 written reflections from 22 teen participants. We found that adolescents' reflection was primarily descriptive in nature, and that framing gameplay around personal values was an effective way of supporting reflection on human behavior and society more broadly. We surface findings around different reflection styles and corresponding needs for assistance and scaffolding. We discuss how our findings could be used for game literacy pedagogy, and present design implications for systems that could support game literacy in everyday play. We contribute a mixed-methods empirical understanding of how teenagers reflect in and on games.
\end{abstract}

\ccsdesc[500]{General and reference~Empirical studies}
\ccsdesc[500]{Applied computing~Computer games}
\ccsdesc[500]{Social and professional topics~Adolescents}
\ccsdesc[300]{Applied computing~Education}
\ccsdesc[100]{Applied computing~Annotation}

\keywords{Video games, adolescents, reflection, mixed-methods, scaffolding, within-subjects}



\maketitle

\section{Introduction}

Video games have become a significant part of adolescence around the world. As of 2024, 85\% of American teens (aged 13-19) report playing video games, with 41\% reporting playing at least once a day \cite{pew2024teensvideogames}. Playing a game is an interpretive act: players make sense of narrative, infer meaning from systems and mechanics, and situate what they encounter against their own experience \cite{Antognozzi_Alessandro_Sacco_2025}. Through this interpretive work and consistent reengagement with broader communities around play, games can have highly meaningful effects on people’s lives \cite{devasia2025would, Possler_2024, Daneels_Bowman_Possler_Mekler_2021}. Indeed, recent research with adolescents showed that ``gaming experiences, particularly when combined with reflective practices, facilitate emotional reappraisal and self-awareness'' \cite{Munteanu_Mo_Potapov_George_Miller_Singh_2026}.

During adolescence, children begin to construct coherent accounts of who they are and what they value \cite{habermas2000getting}. One way adolescents build their identities is by making meaning of everyday media experiences \cite{arnett1995adolescents}, reflecting on its relation to their own lives and values \cite{oliver2011entertainment} and discussing it with others in peer and fan communities \cite{jenkins2006fans}. Meaning created by reflecting on everyday media experiences, including games, may be especially formative during this time \cite{arnett1995adolescents}. For many players, games that go on to affect their adult lives are first played during adolescence \cite{devasia2025would}.

Despite the prevalence and importance of gaming in adolescents' lives, however, adolescents are rarely taught how to critically reflect on games. Media literacy education, which scaffolds how children analyze and reflect upon what they consume, primarily does so through written texts \cite{von2023multimodality}. Yet reflecting on games draws on skills that extend beyond written texts to visual, aural, and interactive elements \cite{fullerton2025well}. Young people's reflection on games has largely been studied within pedagogical settings and educational games \cite{beavis2012video, von2023multimodality}, despite the fact that most of their gaming experiences occur with commercial games outside the classroom. Prior work on player reflection in commercial games has primarily focused on adult players \cite{Mekler_Iacovides_Bopp_2018, Whitby_Iacovides_Deterding_2023} and in developing design frameworks to support reflective play \cite{Khaled_2018, Miller_Gandhi_Whitby_Kosa_Cooper_Mekler_Iacovides_2024}. However, it is difficult to apply implications from this research to adolescents, who are still in the process of learning how to reflect and meaning-make about the world. 

Our broader goal is to research and design systems that foster opportunities for adolescents to reflect on their play outside of pedagogical settings. We believe that this will enhance the positive effects that games can have on teens' lives. To this end, in this work, we examined how adolescents constructed meaning with interactive media through their reflection in and on selected commercial video games played at home.  We explore how adolescents reflect in/on games broadly and how they connect games to their developing personal values. We intend for our findings to inform the design of systems and game literacy programming that can teach adolescents how to critically reflect on their everyday player experiences. To this end, we asked the following research questions:
\begin{enumerate}
    \item How do adolescents reflect broadly in/on commercially-available single-player games?
    \item How do adolescents reflect specifically on their personal values in the context of commercially-available single-player games?
    \item What factors affect how adolescents might reflect in-situ within commercially-available single-player games?
\end{enumerate}

We used the SAVEstate method, a protocol and an associated toolkit for studying reflection in/on digital games \cite{devasia2026savestate}, to collect 2325 annotations and 88 post-game written reflections from 22 adolescents as they played commercial single-player games. We found that the depth of adolescents' reflection during gameplay correlates to their corresponding reflection on the game and that reported mood had a significant effect on reported immersion. We report on how adolescents connected their gameplay experiences to their personal values and reflected more broadly on human behavior and society. We discuss how our findings can be used to inform game literacy pedagogy and offer implications for designing adaptive reflection supports and investigating reflection skills across media beyond games. We contribute a rich empirical mixed-methods exploration of how teenagers reflect in and on games in their at-home play. 

\section{Related Work}
\subsection{Games and Adolescents}
Early portrayals of video games in popular news media centered the prevailing opinion that games can cause a number of deleterious effects on children and adolescents \cite{copenhaver2017video}. These include violence and aggression (e.g. \cite{prescott2018metaanalysis, anderson2010violent}), and the normalization of antisocial behaviors such as toxicity \cite{kowert2020dark, beres2021don}. Excessive video game play has even been classified as a behavioral addiction labeled Internet Gaming Disorder \cite{gentile2017internet}, and specific game design elements, such as microtransactions \cite{zhang2025more}, anonymity \cite{chen2009players}, poorly supported reporting structures \cite{yin2026don}, and ranked competitive mechanics \cite{kwak2015exploring}, have been shown to lead to negative effects on behavior and mental health. 

However, many scholars contend that there is poor evidence for causal links between video games and negative behavioral effects \cite{ferguson2008violent, halbrook2019and, gunter2012causal, ferguson2015angry}. Reasons include confounding effects such as family violence and trait aggression \cite{ferguson2008violent} and criticisms that effect sizes of results showing that video games cause violence are quite small \cite{ferguson2015angry}. Indeed, children have expressed frustration that adults fail to recognize how games benefit their mental health and lived experiences \cite{childrenscommissioner2024digitalplaygrounds}. Gaming has become a core part of the modern childhood experience \cite{pew2024teensvideogames, commonsense2025census}, and research has shown that teenagers can productively use games for their own emotional regulation \cite{Munteanu_Mo_Potapov_George_Miller_Singh_2026} and to build peer relationships \cite{ferguson2013friends, bowman2022social}. Games can also be spaces for teens to engage in identity development \cite{przybylski2012ideal}, and wishful identification with characters who embody positive ideals can lead to self-expansion \cite{shedlosky2014self}.

As such, the ``inexpensive, readily accessible, [and] internationally available'' \cite{kowal2021gaming} commercial games that millions of adolescents play daily are promising everyday venues for scaffolding and teaching reflection. Indeed, as early as the 2000s, \citet{steinkuehler2007massively} outlined how commercial massively multiplayer online games (MMOGs) can be sites for literacy practice, and \citet{squire2004replaying} presented a case study of using \textit{Civilization III} to teach history to underserved students. More recently, \citet{von2023multimodality} explored how middle schoolers engaged with \textit{Minecraft} as an interactive text, finding that students used multimodal symbols to interpret the games and to make decisions during gameplay.

Adolescents are relatively underrepresented in child-computer interaction (CCI) literature and HCI research more broadly \cite{fitton2013challenge, fitton2014working}. This limitation, combined with negativity bias from the aforementioned early media narratives around adolescents and gaming, has likely limited work deeply investigating teens' naturalistic gaming practices \cite{Munteanu_Mo_Potapov_George_Miller_Singh_2026}. We intend to extend the field's understanding of how adolescents reflect during their everyday gameplay and how we can better design systems to support it.

\subsection{Theoretical Groundings of Reflection}
While definitions of reflection in human-computer interaction (HCI) stem from many theoretical and conceptual groundings \cite{Baumer_Khovanskaya_Matthews_Reynolds_Schwanda_Sosik_Gay_2014}, it is generally agreed upon that reflection spans from the simple description or revisiting of an event to more transformative or critical ways of thinking \cite{Baumer_2015, Fleck_Fitzpatrick_2010}; that is, higher orders of reflection lead to changes in behavior or thought processes. However, \citet{dewey2022we} emphasized that reflection must be \textit{taught}, writing that ``we have to learn how to think well, especially how to acquire the general habits of reflecting.'' \citet{schon2017reflective} extended \citet{dewey2022we}'s reflective inquiry to describe how design practitioners develop expertise through ``reflection-in-action''. Similarly, design practitioners engaged in ``reflection-on-action'' through intentional, systematic inquiry that occurs post-activity. 

Education scholars emphasize \textit{scaffolding} and \textit{salience to a learner's experiences} as key parts of the reflection process \cite{dewey2022we, schon1987educating, moon2013reflection, boud2013reflection}. In an HCI context, this suggests that systems designed to support reflection as an outcome should explicitly scaffold a user's reflective process \cite{slovak2017reflective}. However, HCI has not traditionally treated reflection as a process that requires active scaffolding \cite{slovak2017reflective}; as summarized by \citet{kay2014challenges}, the strategy often used in HCI and resulting systems is to ``show the user a graph and hope.'' To worsen matters, reflection is often poorly defined within HCI work or treated as a ``means to an end'' rather than a core design outcome \cite{Baumer_Khovanskaya_Matthews_Reynolds_Schwanda_Sosik_Gay_2014}. These reasons may be why reflection as a design outcome remains ``the most difficult challenge for designers'' \cite{Baumer_2015}. 

This challenge extends to the everyday reflective experiences of technology users, which prior work has examined in terms of when reflection occurs, how it can be elicited, and how it can be measured \cite{mols2016informing, karyda2021data, loerakker2024technology}. Within games, \citet{Mekler_Iacovides_Bopp_2018} found that higher levels of reflection \textit{on} everyday gameplay were relatively rare; however, few studies have investigated players' reflection-\textit{in}-action outside of educational games. In this work, we explore how adolescents reflect in and on selected commercial games outside of pedagogical contexts.

\subsection{Reflection and Meaning-Making in Games}
The idea that games can promote reflection for players is relatively new in player-computer interaction research \cite{Khaled_2018, Mekler_Iacovides_Bopp_2018, marsh2013lingering}. Reflection has been studied in the context of the game design process (e.g. \cite{Denisova_Bopp_Nguyen_Mekler_2021, isbister2010designing, khaled2012tales}) and within educational games \cite{squire2008video, villareale2020reflection}, as reflection is considered to be a prerequisite of learning \cite{boud2013reflection}. Additionally, reflection is often discussed as a design goal for serious games \cite{marsh2016slow}. However, while serious and educational games can certainly have positive effects for children and adolescents \cite{reynard2022digital}, they are generally purpose-built for specific contexts \cite{devasia2026systematic} and are not necessarily reflective of young people's everyday gaming habits \cite{Munteanu_Mo_Potapov_George_Miller_Singh_2026}. 
Recent work has shown that commercial off-the-shelf (COTS) games can be highly emotionally resonant for players \cite{vakeva2026experience, bopp2016negative} and are suggested to be the ``right sort of experience'' for promoting transformative reflection \cite{slovak2017reflective}. Indeed, games have been called ``reflection machines'' \cite{Khaled_2018}, as through interaction with the game, players are encouraged to form hypotheses about the game world and to consider the relationship between reality and virtual identities \cite{gee2003video}. 

While traditional conceptions of player experience (PX) often emphasize flow \cite{csikszentmihalyi1990flow} as the hallmark of optimal gaming \cite{mekler2014systematic}, the flow state and immersion may not actually be conducive to reflection, as when we are immersed in games, we lack analytical perspective and critical distance \cite{Khaled_2018, Iacovides_Cutting_Beeston_Cecchinato_Mekler_Cairns_2022}. Thus, principles for ``reflective game design'' \cite{Khaled_2018} privilege ``outmersion'' \cite{berge2021rotten}: a pattern of breaking immersion in favor of reflection. \citet{Miller_Gandhi_Whitby_Kosa_Cooper_Mekler_Iacovides_2024}'s framework for reflective play specifies \textit{challenging assumptions}, \textit{creating space for reflection}, and \textit{active questioning} as ways to enhance reflection-in-action that can lead to in-game behavior change. Likewise, they suggest \textit{prompting} and \textit{enhancing recall} of the experience as ways to prompt reflection-on-action which can lead to real behavior change. 

While these principles primarily concern explicitly designing games to prompt reflection, everyday gameplay can also support multiple forms of reflection. However, it remains debated what orders of reflection games can elicit. \citet{Mekler_Iacovides_Bopp_2018} found that transformative and critical reflection \cite{Fleck_Fitzpatrick_2010} were mostly absent from everyday player experience, but \citet{Whitby_Iacovides_Deterding_2023} demonstrated that certain in-game events (``endo-game triggers'') can lead to deep, exo-game reflections about players' own lives or broader societal issues. Prior research suggests that such reflection is likely incidental, shaped more by personal and circumstantial factors than by the game itself \cite{bowman2024excited, devasia2025would}; indeed, game designers acknowledge that they cannot control how players feel or reflect \cite{Denisova_Bopp_Nguyen_Mekler_2021}. This makes higher-order reflection difficult to study \cite{devasia2026savestate}, particularly in the everyday settings where adolescents play. However, exploring how adolescents reflect on play is crucial to understanding how we can support their game literacy, which we explore in this work. 

\subsection{Game Literacy}
Scholars have long argued that literacy extends beyond reading and writing printed text to include the ability to make meaning across other media forms, including games \cite{gee2003video, zagal2009ludoliteracy}. Beyond purely \textit{functional} game literacy (basic hardware skills, e.g. operating a gaming console or computer, using a controller, navigating game space), \citet{buckingham2007game} highlight the importance of \textit{critical} game literacy, which ``entails understanding of the wider cultural and social meaning surrounding [games] and the circumstances of their production and consumption''. While this definition could be broadly applied to other media such as film and literature, games differ in that they make meaning not only through representation but through rules, systems, and player action. \citet{bogost2007persuasive} describes this as \textit{procedural rhetoric}, ``the art of persuasion through rule-based representations and interactions''. To this end, \citet{apperley2013model}'s model of critical game literacy encompasses the idea of games as \textit{action} as well as games as \textit{text}, attending to the interplay between what a game represents and what players do within it. This model is inclusive of broader contexts where gameplay occurs, and accommodates the idea that paratexts\footnote{Texts or artifacts that surround a central text, lending that central text meaning, framing and shaping how consumers understand it. \cite{consalvo2017paratexts}.} such as wikis, forums, streams, and videos have a reciprocal relationship with gameplay as well \cite{apperley2013model}.

\citet{fullerton2025well} note that players cannot be expected to ``grow their own aesthetics of games naturally, without prompting or scaffolding'' \cite{fullerton2025well}. Indeed, in studying students in university games courses, \citet{zagal2008novices} found that even students with extensive gaming experience struggled to critically and analytically reason about them, and struggled to articulate their experiences and observations of play. With regards to this study, the ability to critically reflect is an important part of developing games literacy. \citet{zagal2011blogging} demonstrated this using GameLog, a blogging environment designed to support reflective practices around gameplay. Students reported that writing about their play deepened their understanding of games, and their entries ranged from narrative and overview to comparative analysis, hypothesis-testing, and insight. Similarly, \citet{apperley2011literacy} found that action-based classroom projects with games led students to critical reflection. However, much of this work has occurred within structured educational settings \cite{Mekler_Iacovides_Bopp_2018}, and not within the everyday environments that adolescents typically play in. Outside of pedagogical contexts, \citet{fullerton2025well} argue that becoming a thoughtful, ``well-read'' player can be cultivated through practices such as close reading and journaling. To this end, to support adolescents' game literacy outside of formal instruction, we must first investigate how they reflect and meaning-make at a baseline in at-home play of commercial games. In this work, we conduct this investigation broadly, as well as through a values-based approach.

\section{Methods}
\begin{table*}[h]
\centering
\footnotesize
\caption{Participant demographics and study completion metrics. Rows are colored by completion status (orange = completed screening but did not complete onboarding, yellow = completed some study activities but not exit assignment, blue = completed most study activities and the exit assignment). All are included in pre-study summary statistics presented in Table \ref{screening_scores} in Appendix \ref{screening_appendix} Participants highlighted in yellow were included in analysis of in-game annotations and post-game reflections, but not in analysis of the exit assignment. Participants highlighted in blue were included in all analyses.}
\label{tab:participants}
\Description{Demographics and completion metrics for all 30 recruited participants.
Columns list participant ID, age (13--19), gender, grade level (7 through college),
race, device (Windows or MacOSX), selected game, questionnaires completed out of six,
sessions completed out of six, and whether the exit assignment was completed. Rows are
shaded by completion status: eight participants (P6, P9, P16, P21, P24, P25, P26, P27)
completed screening but no study activities; two participants (P8, P11) completed some
sessions but not the exit assignment; the remaining twenty completed most activities
and the exit assignment. Selected games include Undertale, Outer Wilds, Disco Elysium,
Spiritfarer, Final Fantasy VII, Elder Scrolls V: Skyrim, Fallout 4, Life is Strange,
The Walking Dead, Celeste, Final Fantasy X, and Return of the Obra Dinn.}
\begin{tabular}{lllllll ll l}
\toprule
\textbf{PID} & \textbf{Age} & \textbf{Gender} & \textbf{Grade} & \textbf{Race} & \textbf{Device} & \textbf{Selected Game} & \textbf{Questionnaires (/6)} & \textbf{Sessions (/6)} & \textbf{Exit} \\
\midrule
\rowcolor{rowgreen}  P1  & 13 & M & 8 & White & Windows & Elder Scrolls V: Skyrim & 6/6 & 5/6 & \cmark \\
\rowcolor{rowgreen} P2  & 14 & F & 8 & Black/African American & MacOSX & Disco Elysium & 6/6 & 6/6 & \cmark \\
\rowcolor{rowgreen}  P3  & 16 & F & 10 & White & Windows & Undertale & 6/6 & 6/6 & \cmark \\
\rowcolor{rowgreen}  P4  & 19 & F & College & Asian & MacOSX & Undertale & 6/6 & 6/6 & \cmark \\
\rowcolor{rowgreen}  P5  & 18 & M & 12 & Asian & Windows & Disco Elysium & 6/6 & 6/6 & \cmark \\
\rowcolor{rowred}    P6  & 15 & M & 9 & Asian, White & Windows & Undertale & 0/6 & 0/6 & \xmark \\
\rowcolor{rowgreen}  P7  & 15 & M & 9 & Hispanic or Latino, White & Windows & Fallout 4 & 6/6 & 5/6 & \cmark \\
\rowcolor{rowyellow} P8  & 17 & F & 11 & White & Windows & Outer Wilds & 1/6 & 4/6 & \xmark \\
\rowcolor{rowred}    P9  & 15 & F & 9 & White & MacOSX & Undertale & 0/6 & 0/6 & \xmark \\
\rowcolor{rowgreen}  P10 & 18 & F & 12 & Asian & Windows & Life is Strange & 6/6 & 5/6 & \cmark \\
\rowcolor{rowyellow} P11 & 19 & M & College & Hispanic or Latino, White & Windows & Disco Elysium & 1/6 & 3/6 & \xmark \\
\rowcolor{rowgreen}  P12 & 16 & M & 9 & White & Windows & Outer Wilds & 6/6 & 6/6 & \cmark \\
\rowcolor{rowgreen}  P13 & 13 & F & 8 & White & MacOSX & Spiritfarer & 6/6 & 6/6 & \cmark \\
\rowcolor{rowgreen} P14 & 15 & M & 10 & White & MacOSX & Spiritfarer & 5/6 & 4/6 & \cmark \\
\rowcolor{rowgreen}  P15 & 16 & M & 11 & Middle Eastern, White & Windows & Spiritfarer & 6/6 & 6/6 & \cmark \\
\rowcolor{rowred}    P16 & 17 & F & 12 & Asian & MacOSX & Final Fantasy VII & 0/6 & 0/6 & \xmark \\
\rowcolor{rowgreen}  P17 & 14 & M & 9 & White & Windows & Outer Wilds & 5/6 & 5/6 & \cmark \\
\rowcolor{rowgreen}  P18 & 14 & M & 9 & White & Windows & Outer Wilds & 5/6 & 5/6 & \cmark \\
\rowcolor{rowgreen}  P19 & 16 & NB & 10 & White & Windows & Final Fantasy VII & 6/6 & 6/6 & \cmark \\
\rowcolor{rowgreen}  P20 & 13 & M & 8 & White & Windows & Elder Scrolls V: Skyrim & 5/6 & 6/6 & \cmark \\
\rowcolor{rowred}    P21 & 18 & M & 12 & Asian & Windows & The Walking Dead & 0/6 & 0/6 & \xmark \\
\rowcolor{rowgreen}  P22 & 13 & M & 8 & White & Windows & Undertale & 6/6 & 6/6 & \cmark \\
\rowcolor{rowgreen}  P23 & 14 & M & 9 & White & Windows & Outer Wilds & 6/6 & 6/6 & \cmark \\
\rowcolor{rowred}    P24 & 14 & F & 9 & Asian, White & Windows & Celeste & 0/6 & 0/6 & \xmark \\
\rowcolor{rowred}    P25 & 15 & M & 9 & Black/African American & Windows & Final Fantasy X & 0/6 & 0/6 & \xmark \\
\rowcolor{rowred}    P26 & 13 & M & 7 & Black/African American & Windows & The Walking Dead & 0/6 & 0/6 & \xmark \\
\rowcolor{rowred}    P27 & 14 & F & 9 & White & Windows & Outer Wilds & 0/6 & 0/6 & \xmark \\
\rowcolor{rowgreen}  P28 & 16 & F & 10 & Asian, White & Windows & Final Fantasy VII & 6/6 & 4/6 & \cmark \\
\rowcolor{rowgreen}  P29 & 14 & M & 8 & Native American, White & MacOSX & Undertale & 4/6 & 5/6 & \cmark \\
\rowcolor{rowgreen}  P30 & 15 & M & 8 & Hispanic or Latino & Windows & Return of the Obra Dinn & 6/6 & 6/6 & \cmark \\
\bottomrule
\end{tabular}
\end{table*}
In the following sections, we describe our mixed-methods study investigating how adolescents reflect in/on at-home gameplay and how different degrees of reflection scaffolding may affect their experience. The goal of this research was to ask qualitative questions around 1) how adolescents reflect in/on everyday gameplay (RQ1) and how they connect it to their personal values (RQ2), and 2) quantitative questions about personal and scaffolding related factors that affect the depth of these reflections (RQ3). 

\subsection{Participants and Recruitment}

We recruited participants by distributing our screening survey via convenience sampling. The survey was sent to University of Washington's parenting mailing list, private gaming Discords, university Slack boards, and foundry10\footnote{A philanthropic research foundation which creates programming for games and education, where the first author works part time.}'s study interest mailing list. The survey asked basic demographic information, device and hardware specifications, and prior experience with games and associated technologies such as Steam and Discord. Participants were also asked to select the game they were interested in playing for the study from a list predetermined by the first author (see Appendix \ref{app:game_selection_pool} for the list of games and the rationale for their selection). The games were selected based on age appropriateness, relative popularity, and the first author's prior familiarity with their content to facilitate analysis of participant annotations. The inclusion criteria specified that participants must be aged 13-19 and have a Windows or macOS machine. Prior experience with Steam and Discord was preferred but not required. Of the 46 initial responses to the screener, 36 were contacted for participation based on the completeness of their responses (i.e., participants who provided answers to all the screening questions were prioritized) and 30 signed the consent form to enroll (see Table \ref{tab:participants}). Eight participants did not complete the onboarding steps of the study. Twenty two participants (average age = 15.36, 14 M, 7 F, 1 NB) completed a majority of study activities. 

\newcommand{\sparkhist}[1]{%
  \begin{tikzpicture}[baseline=-0.5ex]
    \pgfmathsetmacro{\barw}{0.09}
    \pgfmathsetmacro{\gap}{0.02}
    \pgfmathsetmacro{\maxh}{0.32}
    \foreach \h [count=\i from 0] in {#1} {
      \pgfmathsetmacro{\xpos}{\i*(\barw+\gap)}
      \draw[fill=black, draw=none] (\xpos,0) rectangle ++(\barw, \h*\maxh);
    }
  \end{tikzpicture}%
}

\subsection{The SAVEstate Method}
To conduct this study, we employed the SAVEstate protocol \cite{devasia2026savestate}, intended for collecting naturalistic player reflection during and after gameplay and operationalized through a digital annotation tool called SavePoint. SAVEstate outlines scaffolding for two phases of player experience: \textit{reflection-in-action} and \textit{reflection-on-action}. In the reflection-in-action phase, players annotate their gameplay with their in-situ reflections using the SavePoint tool. To ground this otherwise unfamiliar practice, participants were given the parallel of taking annotations on an assigned book from school. In the reflection-on-action phase, which occurs after players complete their game session, players are given the option to write a reflection on their experience. They can review their gameplay and annotations and edit the reflection accordingly. We chose to use SAVEstate in this study because it enabled us to collect data from teens remotely, allowing them to reflect on their play within their own ecologically valid contexts. 

Our three study conditions are based on the specifications for \textit{degrees of scaffolding} and \textit{level of review} outlined in the SAVEstate method \cite{devasia2026savestate}. We modified the SavePoint tool to operationalize these conditions through the tool interface itself. The conditions are as follows: 
\begin{figure*}[h]
    \centering
    \includegraphics[width=0.9\linewidth]{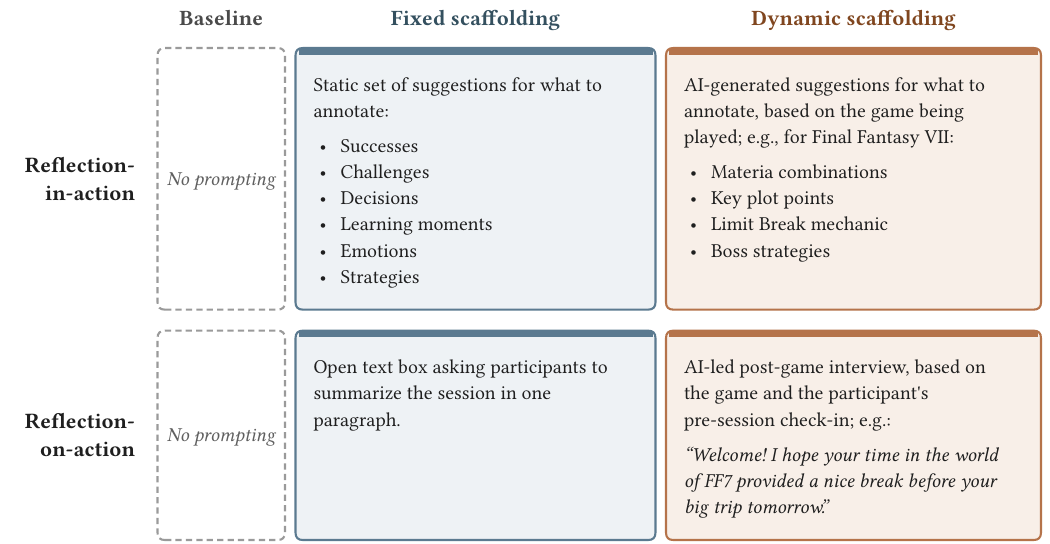}
    \caption{A diagram showing how each SAVEstate phase was scaffolded in each of the conditions. The corresponding interfaces can be viewed in Appendix \ref{conditions}.}
    \label{fig:conditions}
    \Description{A two-part figure describing the study's scaffolding conditions. The upper
part is a two-by-two grid with columns for fixed and dynamic scaffolding and rows for
the reflection-in-action and reflection-on-action phases. Fixed scaffolding in-action
gives a static list of suggested annotation topics: successes, challenges, decisions,
learning moments, emotions, and strategies. Dynamic scaffolding in-action gives
AI-generated, game-specific suggestions, shown here for Final Fantasy VII: materia
combinations, key plot points, limit break mechanic, and boss strategies. Fixed
scaffolding on-action provides an open text box asking participants to summarize the
session in one paragraph. Dynamic scaffolding on-action provides an AI-led post-game
interview personalized to the game and to information the participant entered at the
start of the session. The lower part shows corresponding screenshots of the SavePoint
interface for each of these four cells. A footnote states that the baseline condition
is not shown because no prompting is given in either phase.}
\end{figure*}
\begin{itemize}
    \item \textbf{Baseline scaffolding condition}: 
    This condition represents a \textit{low} level of scaffolding for reflection-in-action and a \textit{low} support for reflection-on-action, as defined in the original SAVEstate protocol \cite{devasia2026savestate}. Articulation of reflection in this condition was intended to be user-initiated and emergent to their own experiences.  
    \begin{itemize}
        \item \textit{Reflection-in-action phase:} Participants are given no instructions as to when and how to annotate and can do so as they choose. 
        \item \textit{Reflection-on-action phase:} Participants are not prompted to make a post-game reflection. 
    \end{itemize}
    \item \textbf{Fixed scaffolding condition}: 
    This condition represents a \textit{medium} level of scaffolding for reflection-in-action and a \textit{medium} support for reflection-on-action, as defined in the original SAVEstate protocol \cite{devasia2026savestate}. As suggested in \citet{devasia2026savestate}, we offered participants a set of suggestions for what to reflect on without being prescriptive.
    \begin{itemize}
        \item \textit{Reflection-in-action phase:} Participants are given pre-set suggestions for what to annotate during their gameplay at the beginning of their session through the SavePoint tool interface (see Figure \ref{fig:conditions} for example).
        \item \textit{Reflection-on-action phase:} Participants are provided with a text box where they are prompted to write a free-form reflection through the SavePoint tool interface (see Figure \ref{fig:conditions}).
    \end{itemize}
    \item \textbf{Dynamic scaffolding condition}: 
     This condition represents a \textit{high} level of scaffolding for reflection-in-action and a \textit{high} support for reflection-on-action, as defined in the original SAVEstate protocol \cite{devasia2026savestate}. This condition was primarily experimental, and was meant to offer a high level of tailored support for reflection through AI-generated suggestions and system-initiated prompting.  
     \begin{itemize}
        \item \textit{Reflection-in-action phase:}  Participants are given AI-generated suggestions through the tool interface for what to annotate during their gameplay at the beginning of their session, dependent on the game they are playing (see Figure \ref{fig:conditions} for example). The system also prompts annotation if it is not detected for five minutes.
        \item \textit{Reflection-on-action phase:} Participants engage in an AI-mediated interaction through the tool interface designed to prompt transformative and critical levels of reflection (see Figure \ref{fig:conditions} for example). This interaction used the Gemini 3 Flash model API and was designed around a four-phase protocol based on \citet{Fleck_Fitzpatrick_2010}'s levels of reflection (see Appendix \ref{ai_design}). The interaction was capped at a maximum of ten questions to minimize participant burden. A validation step assessed whether each participant response substantively addressed the preceding question, redirecting participants who gave off-topic or minimal answers without penalizing them or advancing the interview phase.  
    \end{itemize}
\end{itemize}
\subsection{Study Design and Data Collection}
We used a within-subjects design in which each participant completed six gameplay sessions, two sessions per three conditions (baseline, fixed, and dynamic; see Figure \ref{fig:conditions}), with conditions counterbalanced across participants using a Latin square. 

\begin{table*}[t]
\centering
\footnotesize
\caption{Instruments administered, with rationale and study phase.}
\label{tab:measures}
\Description{Six instruments administered during the study, with rationale and phase.
The SRIS-R self-reflection subscale and the IGDT-10 were administered at screening
(Phase 0) to characterize trait reflectiveness and baseline problematic gaming. The
PANAS-SF was administered at both screening and exit (Phases 0 and 3) to measure
changes in positive and negative affect. The R2T2 and IEQ-SF were administered after
each session (Phase 2) to assess reflection without rumination and immersion
respectively. The miniPXI was administered at the exit assignment (Phase 3) to evaluate
overall player experience.}
\begin{threeparttable}
\begin{tabular}{p{2.9cm} p{7.0cm} p{2.6cm}}
\toprule
\textbf{Scale} & \textbf{Rationale} & \textbf{Study Phase} \\
\midrule
Self-Reflection and Insight Scale Revised (SRIS-R, self-reflection subscale) \cite{banner2024reliability, grant2002self}
& Characterizes trait-level reflective tendency, which may cause differences in reflection quality across conditions independent of scaffolding.
& Screening (Phase 0) \\
\addlinespace
Internet Gaming Disorder Test (IGDT-10) \cite{kiraly2017validation}
& Establishes baseline understanding of existing problematic gaming behaviors.
& Screening (Phase 0) \\
\addlinespace
Positive and Negative Affect Schedule Short Form (PANAS-SF) \cite{thompson2007development}
& Measures changes in positive and negative affect. Deployed to understand the general trajectory of participants' mood over course of study. 
& Screening, Exit (Phases 0, 3) \\
\addlinespace
Reflection, Rumination, and Thought in Technology scale (R2T2) \cite{loerakker2024technology}
& Evaluates whether SavePoint encouraged reflection and self-focused thinking without prompting rumination.
& Post-session (Phase 2) \\
\addlinespace
Immersion Experience Questionnaire Short Form (IEQ-SF) \cite{cutting2025development, jennett2008measuring}
& Measures feelings of immersion in the game. Deployed to understand how annotating and the provided scaffolding may have affected immersion.
& Post-session (Phase 2) \\
\addlinespace
Player Experience Inventory Short Form (miniPXI) \cite{haider2022minipxi, vanden2016design}
& Evaluates overall player experience. Deployed to understand how annotating and the provided scaffolding may have affected the overall experience. 
& Exit assignment (Phase 3) \\
\bottomrule
\end{tabular}
\end{threeparttable}
\end{table*}

\subsubsection{Phase 0: Screening}
Prospective participants completed a screening survey assessing baseline measures of the SRIS-R, IGDT-10, and PANAS-SF (see Table \ref{tab:measures}). Responses to these measures were used for description and were not used as screening criteria. The survey also asked participants to select a game they would play for the duration of the study. The screening survey was anonymous for participants under 18 as they were asked to leave a parent's email address. The first author contacted parents (or the participants directly if they were 18 or older) and asked them to fill out the consent form. Once consent was granted, participants were given a link to an optional study Discord server for ease of communication and logistics throughout the study period. 

The mean score for the self-reflection subscale of SRIS-R was 32.43 $\pm$ 5.24, within range of values presented in the original validation paper (32.8 $\pm$ 6.64 \cite{banner2024reliability}). Two participants met the criteria for Internet Gaming Disorder as assessed by the IGDT-10. PANAS-SF scores were within range of values previously identified for adolescent participants \cite{huebner1996interrelationships}.

\subsubsection{Phase 1: Study Entry Assignments} \label{phase1}
Before receiving their selected game, participants were required to 1. download and complete a test session using SavePoint and 2. complete a value alignment exercise adapted from \citet{lundgren2012bull} (see Appendix \ref{app:reflection_exercise}). This assignment asked participants to identify their values in the domains of work/education, leisure, relationships, and personal growth/health. Then, they ranked how social media, games, and AI (three widely used interactive technologies among adolescents \cite{pew2024teensvideogames, Faverio_Park_Gottfried_2026, McClain_Anderson_Sidoti_Bishop_2026}) helped or harmed their ability to live by their values in each domain on a Likert scale from 1 (This technology makes me lose touch with my values in this area) to 7 (This technology helps me live fully by my values in this area). 

\subsubsection{Phase 2: Study Phase} At the beginning of each study session, participants were asked to provide three words that described how they were currently feeling and something on their mind. Based on their study condition that week, they would then receive suggestions for what to annotate during their session (see Figure \ref{fig:conditions}). At the end of their session, they would possibly receive a prompt for post-game reflection based on their condition (see Figure \ref{fig:conditions}). Upon exiting SavePoint, all participants were prompted to fill out the questionnaire containing items from the R2T2 \cite{loerakker2024technology} and IEQ-SF \cite{cutting2025development}. 

\subsubsection{Phase 3: Study Exit Assignment} At the end of the study period, participants were administered an exit survey. In addition to the PANAS-SF and miniPXI\footnote{PANAS-SF scores did not change significantly over the course of the study (see Table \ref{screening_scores} in Appendix \ref{screening_appendix}). We evaluated miniPXI scores against benchmark data, finding that all subscale scores were higher than the lower fence, barring `clarity of goals' and 'mastery'.}, participants were asked to use their annotations to write a paragraph in their own words about what they believed the game's core message to be and why they believed that the developers made the game. Then, each participant was provided their initial written responses from the value alignment exercise and asked to rate how much they believed the game made them consider their values on a Likert scale 1-5. They were also asked to qualitatively explain why they provided the ranking. To investigate if their beliefs about social media, games, or AI had shifted over the course of the study, they were readministered the value alignment exercise described in Section \ref{phase1}. Finally, participants were asked to order the tool conditions from most liked to least liked and to explain their ordering. After completion of the assignment, participants were thanked and sent a gift card valued at \$50 USD. 

\subsection{Privacy, Ethics, \& Positionality} This study was reviewed and approved by the Institutional Review Board at the University of Washington. Sensitive data from the screening survey (namely underage participants' names and contact information) was stored in a secure file only accessible by the first and last authors. Study data was stored in a private Amazon Web Services (AWS) account only accessible by the first author. In the consent form, parents were asked to agree to their child's interactions with Google Gemini. No participant identifiers, pseudonymous or otherwise, were included in API requests or metadata. The transmitted context comprised of the game's name, participant answers to the pre-session mood check and what was on their mind, and the participant’s typed responses within the chat. Prior to analysis, all personally identifiable information was removed from provided questionnaire responses and data generated by the study tool. Our team brings expertise in child-computer interaction, psychology, and human-centered design and the first author additionally has prior experience in the gaming industry. Several other authors bring lived experiences as parents of teenagers and avid gamers. We acknowledge that our diverse research and industry backgrounds as well as our personal experiences shape the interpretations reported upon in this paper.

\section{Analysis}

\subsection{Qualitative}
For the value alignment exercise participants completed in their entry assignment, we provide a descriptive overview of participant responses across the four value alignment domains, highlighting recurring patterns and illustrative quotes.

To code participants' annotations, the first author developed a deductive codebook based on \citet{Fleck_Fitzpatrick_2010}'s levels of reflection (see codebook in Appendix \ref{deductive_appendix}). Then, the first and second author used the codebook to label 248 annotations from 12 sessions (from Week 1), constituting 10.67\% of the dataset. As our categories were ordinal, we used weighted Cohen's kappa to determine interrater reliability (IRR), which was calculated to be 0.683, representing substantial agreement \cite{landis1977measurement}. After discussing and finalizing interpretations, the first and second author proceeded to split the dataset and independently code each half. We additionally used this codebook to deductively code participants' reflection-on-action, which included free-form reflections (fixed scaffolding condition only), participant responses in the AI interaction\footnote{Some participants exited the interaction midway, and there were occasionally technical failures. In these cases, we coded their responses up to where they skipped or the interaction failed.} (dynamic scaffolding condition only), and reflections from the exit assignment. Annotations were anonymized by participant ID, and reflections-on-action were completely anonymized such that neither coder could see who wrote them. 

\subsection{Quantitative} \label{quant}

Based on observations from the initial value alignment survey as well as the qualitative coding process, we performed k-means clustering (verifying cluster number with the elbow curve \cite{kodinariya2013review}) on the following data.
\begin{itemize}
    \item \textit{Participants' in-game annotations.} The three resulting clusters (silhouette score = 0.49) represented annotation behavior groups, which we discuss further in Section~\ref{ria_rq1}.
    \item \textit{Attitudes towards AI.} We observed split opinions towards AI in the initial value alignment survey and performed clustering on participants' Likert ratings of how strongly they believed AI aligned with their values. The two resulting clusters (silhouette score = 0.49) showed a group that was much more skeptical towards AI ($n = 7$, mean value score = 1.93) and a group that was neutral towards AI ($n = 17$, mean value score = 3.97). We performed the same clustering on participants' exit survey responses and found that 17/20 of participants who answered the exit survey remained in their initial groupings. Of the remaining three, one participant (P3) became more skeptical and two participants (P5, P22) became more neutral towards AI.
\end{itemize}

We then fit three mixed-effects models corresponding to our primary outcomes of interest: 1. reflection depth, 2. immersion, and 3. perceived reflective utility of the scaffolding tool. Across these models, we separated within-participant effects from between-participant effects by person-mean centering predictors that varied across a participant's sessions, mood, and annotation rate. The \textit{within} component is a session's deviation from that participant's own mean (e.g., annotating more than one usually does), and the \textit{between} component is the participant's own mean, standardized (e.g., being someone who annotates a lot in general). Additionally, primary models retain only condition, session order, and these within- and between-participant terms; participant-level covariates (SRIS-R, age, gender, AI attitude, and annotation style group) were instead tested in sensitivity models, which we report where they differ from the primary models. These are described below. Results are presented in Section~\ref{rq2}.

\begin{enumerate}
    \item \textit{Reflection depth:} To evaluate whether scaffolding condition affected the depth of participants' in-situ reflections, we fit a cumulative link mixed model (CLMM) with annotation-level R-codes (R0-R4) as an ordinal outcome using the following model\footnote{To utilize participants' self-reported pre-session mood as a variable in our models, we used a Python library for VADER (Valence Aware Dictionary and sEntiment Reasoner) \cite{hutto2014vader}. Compound scores natively range from -1 (most negative) to +1 (most positive); we rescaled these to a 0--1 range for interpretability and comparability with our measures.}:
    \begin{equation*}
\begin{aligned}
\text{Reflection Depth (R0--R4)} \sim\ & \text{Condition (3)} + \text{Mood}_{\text{within}}\\
& + \text{Session Order} + \text{Note Position}\\
& + \text{Annotation Rate}_{\text{within}}\\
& + \text{Annotation Rate}_{\text{between}}\\
& + (1 \mid \text{Participant}) + (1 \mid \text{Session})
\end{aligned}
\end{equation*}
    Each session was given a unique identifier, so that the random intercepts model annotations nested within sessions within participants. Note position (an annotation's relative position within its session, from first to last) was included to account for changes in depth over the course of a session. Fixed effects were tested with likelihood-ratio tests. We additionally tested if the condition x AI attitude interaction improved model fit and if session order predicted pre-session mood, but found no evidence for either.

    \item \textit{Immersion:} To test whether scaffolding condition affected participants' sense of immersion within the game, we fit the following linear mixed model (LMM):
    \begin{equation*}
\begin{aligned}
\text{Immersion (IEQ-SF)} \sim\ & \text{Condition (3)} + \text{Mood}_{\text{within}}\\
& + \text{Mood}_{\text{between}} + \text{Session Order}\\
& + \text{Annotation Rate}_{\text{within}}\\
& + \text{Annotation Rate}_{\text{between}}\\
& + (1 \mid \text{Participant})
\end{aligned}
\end{equation*}
    We additionally tested the interactions condition x AI attitude and condition x annotation style, but neither improved model fit.

    \begin{table*}[h]
\centering
\footnotesize
\caption{Mean (SD) value alignment ratings by technology, life domain, and timepoint (scale 1--7, where 1 = greatly harms and 7 = greatly helps living by one's values). One-way ANOVAs compared participant perceptions of social media, games, and AI within each domain at each timepoint.}
\label{tab:value-alignment}
\Description{Mean and standard deviation value alignment ratings on a 1 to 7 scale for
social media, games, and AI, across four life domains at pre-test and post-test, with
one-way ANOVA F statistics. Games are rated highest and AI lowest in every domain and
at both timepoints. Leisure and recreation shows the largest and most robust
difference, significant at both timepoints. Work/education and personal growth/health
are significant only at post-test, and relationships only at pre-test. Significance
stars reflect Benjamini-Hochberg corrected p-values.} 
\begin{threeparttable}
\begin{tabular}{llcccc}
\toprule
 & & \multicolumn{3}{c}{\textit{Technology}} & \\
\cmidrule(lr){3-5}
\textbf{Domain} & \textbf{Time} & \textbf{Social Media} & \textbf{Games} & \textbf{AI} & \textbf{$F$} \\
\midrule
Work / Education & Pre  & 4.04 (1.33) & 4.12 (1.23) & 3.21 (1.64) & $F(2,69)=3.09$ \\
                  & Post & 3.55 (1.05) & 3.90 (1.21) & 2.80 (1.32) & $F(2,57)=4.39^{*}$ \\
\addlinespace
Leisure / Recreation & Pre  & 4.50 (1.98) & 5.50 (1.72) & 3.33 (1.17) & $F(2,69)=10.29^{***}$ \\
                      & Post & 4.50 (1.73) & 5.30 (1.08) & 3.25 (1.21) & $F(2,57)=11.38^{***}$ \\
\addlinespace
Personal Growth / Health & Pre  & 3.29 (1.57) & 4.00 (1.35) & 3.38 (1.41) & $F(2,69)=1.72$ \\
                          & Post & 3.75 (1.68) & 4.30 (1.17) & 3.10 (1.29) & $F(2,57)=3.68^{*}$ \\
\addlinespace
Relationships & Pre  & 4.25 (1.26) & 4.62 (1.13) & 3.58 (1.10) & $F(2,69)=4.91^{*}$ \\
              & Post & 3.55 (1.39) & 3.85 (1.09) & 3.50 (1.10) & $F(2,57)=0.50$ \\
\bottomrule
\end{tabular}
\begin{tablenotes}
\footnotesize
\item \textit{Note.} $F$ values reflect the omnibus one-way ANOVA within each domain $\times$ timepoint cell. Significance stars reflect Benjamini-Hochberg (FDR)-corrected $p$-values. $^{*}p<.05$. $^{***}p<.001$. 
\end{tablenotes}
\end{threeparttable}
\end{table*}

    \item \textit{Reflective utility of scaffolding:} To test whether scaffolding condition affected how participants perceived the reflective utility of the tool, we fit a linear mixed model with session-level R2T2 scores as the outcome, using the same fixed and random effects structure as Model 2. We tested the same interactions as in the previous models but neither improved model fit.
\end{enumerate}

\section{Findings}
\subsection{Overview} \label{overview}
We collected data from a total of 117 sessions from 22 participants. Of these, 9 sessions had missing video or annotation data due to technical failure of the data collection tool, resulting in a total of 2325 annotations from 107.61 hours of gameplay video across 108 complete sessions. 

Participants used a total of 109 unique words when describing their pre-session mood, the most frequent of which were tired (19.18\%), excited (7.67\%), happy (5.75\%), bored (5.48\%), and focused (4.38\%). VADER scores for participants' mood responses averaged to 0.481 across the 117 questionnaires collected. Participants' average mood across weeks stayed relatively consistent, indicating that engagement did not significantly change over the course of the study. Mood did not vary significantly by condition.

Immersion trended slightly downwards over the course of the study but did not vary significantly by condition (see Figure \ref{fig:ieq_sf} in Appendix \ref{findings_figures}). We interpreted this to indicate that participants did not find the additional scaffolding and annotation suggestions to significantly hamper their immersion. Scores on the R2T2 scale trended slightly upwards over the course of the study (see Figure \ref{fig:r2t2_subscales} in Appendix \ref{findings_figures}), but did not vary significantly by condition, despite the tool providing additional reflection scaffolding in the form of pre-session annotation suggestions and prompts for post-game reflection. 

Finally, participants pre/post ratings for the value alignment exercise are shown in Table \ref{tab:value-alignment}; we particularly observed proportionally lower alignment with AI as compared to social media in games in both the pre and post surveys. This served as grounding for initial attitudes and potential attitudinal shifts within the domains of interest (work/education, leisure, relationships, and personal growth/health). Participants rated games as significantly more aligned with their values than AI in leisure/recreation both before ($t = 5.11$, $p < .001$) and after the study ($t = 5.65$, $p < .001$) and rated social media as more aligned than AI in leisure/recreation at both timepoints as well (pre: $t = 2.49$, $p = .017$; post: $t = 2.65$, $p = .012$). At pre-test only, participants also rated games as more aligned with their values than AI in relationships ($t = 3.23$, $p = .002$); this difference did not emerge at post-test. In the post-test, for work/education, participants rated games as more aligned with their values than AI ($t = 2.75$, $p = .009$). In personal growth/health, participants likewise rated games as more aligned than AI ($t = 3.07$, $p = .004$) in the post-test. 

\subsection{RQ1: How do adolescents reflect broadly in/on commercially-available single-player games?}
\subsubsection{Reflection-in-Action} \label{ria_rq1} 
The vast majority of participants' reflection-in-action constituted description and reflective description. 57\% of annotations were coded as R0 (description), 31.88\% were coded as R1 (descriptive reflection), and 10.62\% were coded as R2 (dialogical). Transformative (R3) and critical (R4) reflections were exceedingly rare, making up about ~0.5\% of the dataset together. An overview of the inductive codes shows that participants most frequently annotated about the game's mechanics (see Table \ref{tab:qual-themes-combined} in Appendix \ref{findings_figures}). 

\begin{figure*}
    \centering
    \includegraphics[width=0.75\linewidth]{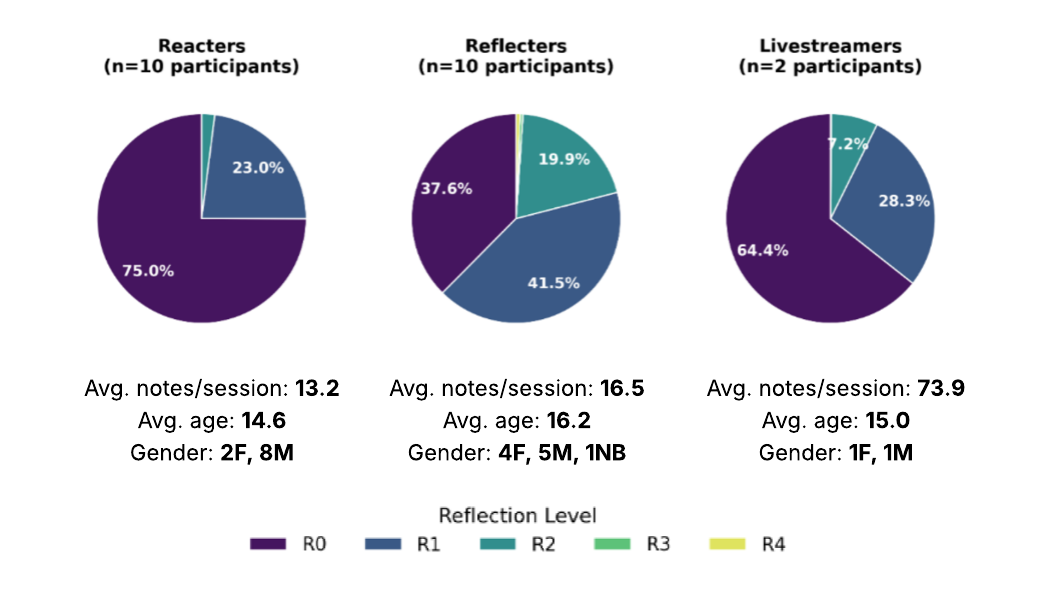}
    \caption{Reflection level distribution and demographics by annotation style group.}
    \label{fig:annotation_clusters}
    \Description{Three pie charts showing the distribution of reflection levels R0 through
R4 for each annotation-style group. Reacters (n=10) are 75.0 percent R0 and 23.0
percent R1, with almost no deeper reflection; they averaged 13.2 notes per session, age
14.6, and comprised 1 female and 9 male participants. Reflecters (n=10) are 37.6
percent R0, 41.5 percent R1, and 19.9 percent R2; they averaged 16.5 notes per session,
age 16.2, and comprised 3 female, 6 male, and 1 non-binary participants. Livestreamers
(n=2) are 64.4 percent R0, 28.3 percent R1, and 7.2 percent R2; they averaged 73.9
notes per session, age 15.0, and comprised 1 female and 1 male participant. Despite
writing roughly five times as many notes, Livestreamers show shallower reflection than
Reflecters.}
\end{figure*}

Our k-means clustering process revealed three distinct groups of annotation styles as determined by number and depth of annotations. The first cluster, the \textit{Reacters}, were characterized by overall low reflection depth (75\% R0 annotations) as well as relatively few notes taken overall. This group was predominantly made up of the younger male participants (see Figure \ref{fig:annotation_clusters}). The second cluster, the \textit{Reflecters}, did not take significantly more annotations than the \textit{Reacters}, but displayed half the incidence of R0 reflections (37.6\%) and 20\% of annotations coded as R2 or higher (see Figure \ref{fig:annotation_clusters}). The average age of this group was higher and more equally split between genders. 

We called the final cluster the \textit{Livestreamers} and note that they comprise of two outliers in our dataset, namely P17 and P28. Together, these two participants generated a plurality of notes within our dataset (31.78\%) and annotated in a stream of consciousness style that evoked `livestreaming' to an invisible audience. Many of their notes addressed the researcher as a third party; P28 stated that for her, this stemmed partially from confusion on what to annotate on, so she ``just wrote like [she] was talking to someone while playing.'' Their overall reflection depth makeup fell between the Reacters and Reflecters (see Figure \ref{fig:annotation_clusters}). 

When viewing annotation theme by archetype (see Table \ref{tab:themes-by-archetype} in Appendix \ref{findings_figures}), we observed that each archetype annotated about each theme in relatively equal proportion; however, with a few exceptions. Reflecters tended to annotate less about affect as compared to Reacters and Livestreamers (5.8\% vs. 17\% and 16.3\%, respectively), and also addressed a third party proportionally less (3.9\% vs. 9.2\% and 9.6\%, respectively). Reflecters also tended to annotate about the narrative more than Reacters and Livestreamers (16.6\% vs. 5.1\% and 8.8\%, respectively). 

Some participants believed that the annotations were helpful for ``gain[ing] knowledge in-game’’ (P5) as well as ``keep[ing] track of what [they] were doing’’ (P2), and made it easy to ``look back on what [they] had accomplished [because] they would have forgot stuff without it’’ (P22). On a higher level of reflection, other participants believed that annotating the game helped them ``think a bit more about [it]’’ (P17), and that it was helpful for ``mak[ing] sense of feelings and how they arise'' (P4) and ``analyz[ing] the game better, consequently helping [them] feel more engaged’’ (P10). However, some participants discussed not knowing what to say, and P3 suggested the inclusion of ``prompts to answer if you didn’t know what to write…something optional but could help you reflect more.''

\subsubsection{Reflection-on-Action} \label{rq1_roa}
Participants produced reflection-on-action in two forms: post-session responses in the fixed and dynamic scaffolding conditions, and a post-study writing assignment completed by all
participants (see Table \ref{tab:roa}).

\begin{table*}[ht]
\centering
\footnotesize
\caption{Distribution of reflection levels (R0--R4) across reflection-on-action sources. The baseline scaffolding condition included no post-game reflection by design. The responses column shows partial or complete responses received; missing responses were skipped by participants.}
\label{tab:roa}
\Description{Distribution of reflection levels R0 through R4 across three
reflection-on-action sources. Fixed scaffolding received 38 of 41 possible responses,
distributed as 32 percent R0, 26 percent R1, 37 percent R2, 5 percent R3, and no R4.
Dynamic AI-assisted scaffolding received 30 of 39 responses, distributed as 7 percent
R0, 43 percent R1, 37 percent R2, 13 percent R3, and no R4. The post-study assignment
received 20 of 22 responses, distributed as 5 percent R0, 10 percent R1, 30 percent R2,
30 percent R3, and 25 percent R4. R4 critical reflection appeared only in the post-study
assignment. The baseline condition included no post-game reflection by design.}
\begin{threeparttable}
\begin{tabular}{lcccccc}
\toprule
\textbf{Source} & \textbf{Responses} & \textbf{R0} & \textbf{R1} & \textbf{R2} & \textbf{R3} & \textbf{R4} \\
\midrule
Fixed scaffolding (written)          & 38/41 & 12 (32\%) & 10 (26\%) & 14 (37\%) & 2 (5\%)  & 0 \\
Dynamic scaffolding (AI-assisted)        & 30/39 & 2 (7\%)   & 13 (43\%) & 11 (37\%) & 4 (13\%) & 0 \\
\addlinespace
Post-study assignment     & 20/22 & 1 (5\%) & 2 (10\%) & 6 (30\%) & 6 (30\%) & 5 (25\%) \\
\bottomrule
\end{tabular}
\footnotesize
\end{threeparttable}
\end{table*}

\begin{table*}[h]
\centering
\footnotesize
\caption{How participants ranked the three study conditions, from favorite (1st) to least favorite (3rd) ($N = 20$). Participants in the \textit{Reacter} group showed preference for the baseline scaffolding condition, while participants in the \textit{Reflecter} group showed preference for the fixed scaffolding condition. The dynamic scaffolding condition was generally disliked across the study.}
\label{tab:condition-rankings}
\Description{Participant rankings of the three study conditions from favorite to least
favorite, with reasons cited (N = 20). The baseline condition with no prompting
received 8 first-place, 11 second-place, and 1 third-place ranking, cited as involving
the least writing. The fixed written condition received 10 first-place, 6 second-place,
and 4 third-place rankings, cited as allowing participants to think freely and revisit
what they did. The dynamic AI condition received 2 first-place, 3 second-place, and 15
third-place rankings, with reasons including technical issues (9 participants), AI
questions being unhelpful for reflection (7 participants), and moral objections to AI
use.}
\begin{threeparttable}
\begin{tabular}{lccc p{5.5cm}}
\toprule
\textbf{Condition} & \textbf{1st} & \textbf{2nd} & \textbf{3rd} & \textbf{Reasons cited} \\
\midrule
Baseline (none)      & 8  & 11 & 1  & Involved the least writing \\
\addlinespace
Fixed (written) & 10 & 6  & 4  & Allowed participants to ``freely think'' (P18), prompted them to ``actually go back and think about what [they] did'' (P3) and ``think [their] own thoughts'' (P30) \\
\addlinespace
Dynamic (AI)       & 2  & 3  & 15 & Technical issues ($n=9$); AI questions unhelpful to reflection ($n=7$); moral objections to AI use \\
\bottomrule
\end{tabular}
\end{threeparttable}
\end{table*}

Across all forms of reflection-on-action, R0 and R1 reflections were primarily recountings of what the participant did in the session. In the exit assignment, R0 and R1 responses (P1, P18, P30) primarily described the events of the game with no attempt to postulate at a higher meaning, or simply stated that they did not know. 

In post-game reflections, R2 reflections more deeply explored the relationship between participants' actions and in-game learnings, e.g., ``The experience playing this game made me really think about my choices when it came to what I wanted to say to people. The idea of knowing that you can change a conversation with one choice made me more analytical of what I was trying to learn. I have been able to use what I know to make decisions to benefit my understanding significantly'' (P5, \textit{Disco Elysium}). In the exit assignment, R2 reflections primarily commented on the game's mechanics without contextualizing it in the broader scope of human behavior or society. For example, P20 said that he believed \textit{The Elder Scrolls V: Skyrim} is about ``doing your essentials to live, [e.g.] if you don't eat food you run out of stamina [or] if you don't sleep you can't use magic.''

R3 reflections primarily commented on players' own behavior or human behavior more broadly. In the post-game reflection, we saw evidence of participants considering or wanting to change their own exo-game behaviors, such as P19 performing a meta-reflection on how they might like to reflect differently within \textit{Final Fantasy VII}: ``I'd like to comment more on decisions / reflect more but apart from a few dialogue choices there haven't been a lot of decisions. So, going forward, I think I'll try to comment more on characterization or lore.'' In the exit assignment participants often described how the game mechanics served as commentary about human behavior. For example, participants who played \textit{Undertale} discussed how the mechanics conveyed the idea of having mercy; e.g., P14: ``Every single encounter, there’s always a way to solve the dispute without the use of violence. When you do choose mercy, the game rewards you with good feelings, but if you choose to kill, you feel guilt.''  

Evidence of R4 reflection was only present in the exit survey writing assignment, where participants were asked to comment on the game's core message and what the developers might have been trying to say about people, society, or the world. For example, P2 wrote how \textit{Disco Elysium} prompted reflection on how ``no society can ever be perfect and that sometimes there really isn’t any moral high ground in life.'' P3 reflected similarly on the world of \textit{Undertale}: ``The humans might dislike the monsters just for the fact that they don't look like them. It also speaks on how when the humans won the war, they forced the monsters underground, which is cruel. Countries using war as a way to take control of others is common, and extremely similar to the in-game story.'' Some participants also tied their game experiences back to historical or current societal problems. P28 and P19 discussed \textit{Final Fantasy VII}'s themes of ``environmental issues, class issues, [and] corporate greed'' (P19) and how ``corrupt government affects lower classes'' (P28). P28 explicitly drew a connection back to current American politics through one of her notes: ``When I said the Shinra 'sounds familiar', it's because something they did reminded me of the current US government.'' P7 wrote similar commentary about \textit{Fallout 4}, stating that ``there are many cases of violence caused by some nuclear devastation...it was a grim outcome that could happen in our future from nuclear war. It showcases how dark and violent the world can be, so we should cherish what we have.'' 

The fixed scaffolding condition was the most popular condition, especially among \textit{Reflecters}, and had relatively high engagement (see Table \ref{tab:condition-rankings}). Participants reported that it ``[allowed them to] actually go back and think about what [they] did'' (P3) and ``made [them] think [their] own thoughts'' (P30). While engagement could not be measured for the baseline scaffolding condition, it was the second most popular, with the primary reason provided being that it involved the least writing. We note that the majority of participants who ranked the baseline condition as their favorite were in the \textit{Reacter} group. 75\% of participants ranked the dynamic scaffolding condition as their least favorite in the exit survey (see Table \ref{tab:condition-rankings}), citing technical issues and unhelpful questions (see Section \ref{limitations}). Additionally, as shown in value alignment results presented in Section \ref{overview}, participants appeared to have underlying negative attitudes towards AI that extended beyond the faulty AI integration in the data collection tool. In the exit assignment, P13 and P15 expressed similar sentiments around disliking ``talking to a robot'' (P13), and P17 stated that ``AI in the current day isn't being used in the right way in my opinion.'' This may have contributed to participants skipping the AI post-game reflection at a much higher rate than in the fixed scaffolding condition and only interacting with the AI for an average of 4.84 responses (out of 10 maximum). However, despite negative attitudes, we note that the AI interaction was much more successful in getting participants to reflect beyond just description (see Table \ref{tab:roa}). More engagement with the AI generally resulted in deeper reflection, which tracked with the design of the interaction itself (average of 4.9 participant responses for R1, 7.5 for R2, 8.0 for R3). We also noted instances of participants sharing relatively personal thoughts with the AI; for example, P2 confessed, ``I feel like I'm very lost about what I want to do right now and it feels like I can't get help from anybody, which might be how the detective [in \textit{Disco Elysium}] feels as well.''


\begin{figure*}
    \centering
    \includegraphics[width=0.7\linewidth]{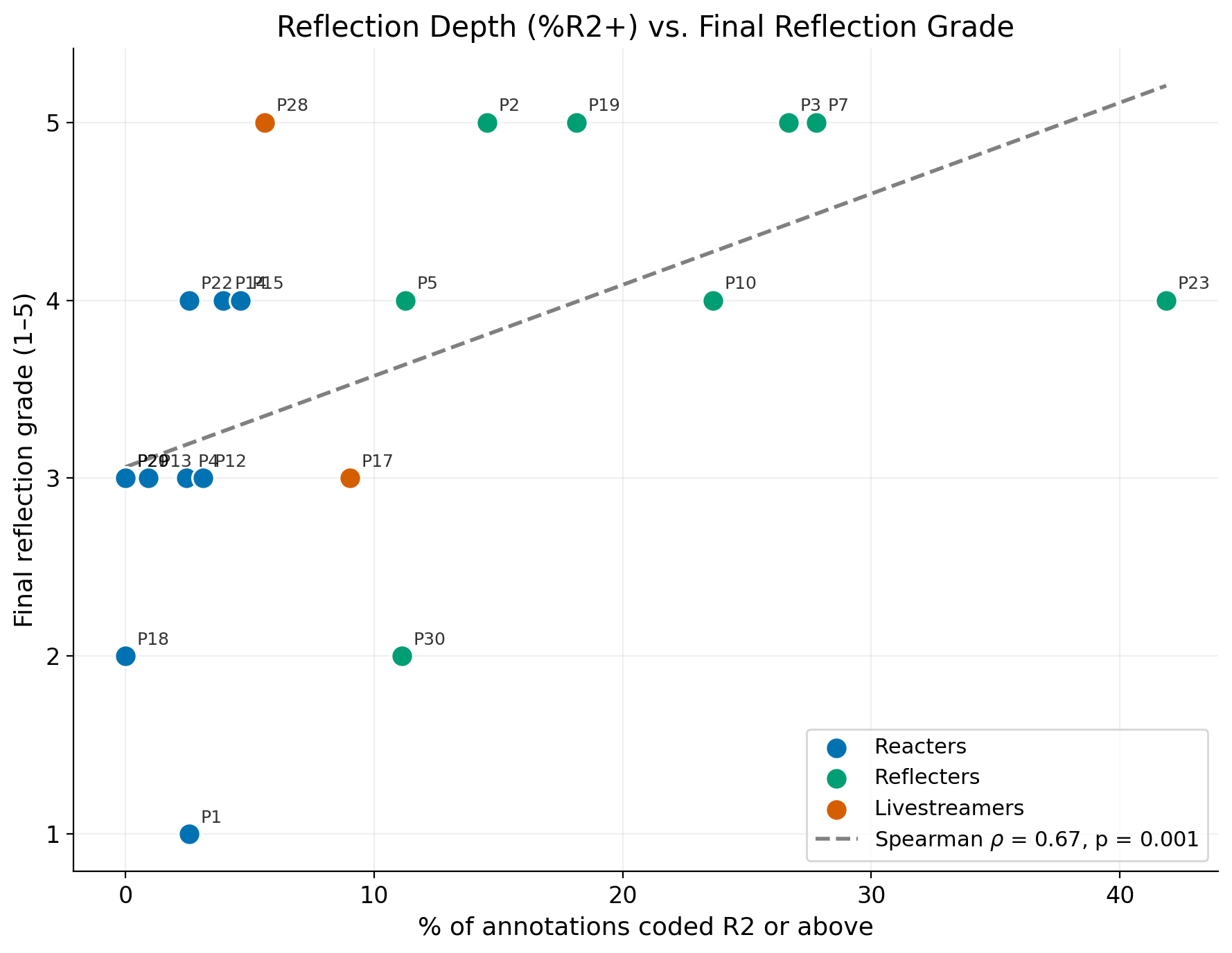}
    \Description{Scatter plot of each participant's percentage of annotations coded R2 or above (x-axis, 0 to about 42\%) against the reflection grade of their final exit assignment (y-axis, 1 to 5). Points are colored by annotation style group, and a dashed regression line slopes upward (Spearman rho = 0.67, p = 0.001). Reacters cluster at the left, below 10\% R2+, with grades from 1 to 4. Reflecters are spread from about 10\% to 42\% R2+ and mostly received grades of 4 or 5. The two Livestreamers fall at low R2+ percentages, one with a grade of 3 and one with a grade of 5.}
    \caption{Correlation between percentage of participant reflection-in-action that went beyond description (R2 or above) on the x-axis and final grade given to exit assignment reflective writing (graded R0-R4, corresponding to levels 1-5) on y-axis. Colors represent annotation style groups (see Section \ref{ria_rq1}).}
    \label{fig:invsonactioncorrelation}
\end{figure*}

When investigating if the quality of reflection-in-action (quantified as the percentage of participant's annotations that were R2+) correlated to the quality of reflection-on-action (reflection code of final writing assignment), a cumulative link model revealed a significant effect ($\chi^2(1) = 6.22, p = 0.013$). This was further corroborated by calculating a Spearman rank-order correlation on the same values, which showed a significant and high-powered correlation ($\rho = .674, p = .001$); a post-hoc sensitivity analysis indicated 92\% power to detect an effect of this magnitude at $\alpha = 0.05$ (n = 20). We visualize this relationship in Figure \ref{fig:invsonactioncorrelation}, which also groups participants by the annotation style clusters discussed in Section \ref{ria_rq1}. 

\subsection{RQ2: How do adolescents reflect specifically on their personal values in the context of commercially-available single-player games?} \label{valuept1}

\begin{figure*}
    \centering
    \includegraphics[width=0.7\linewidth]{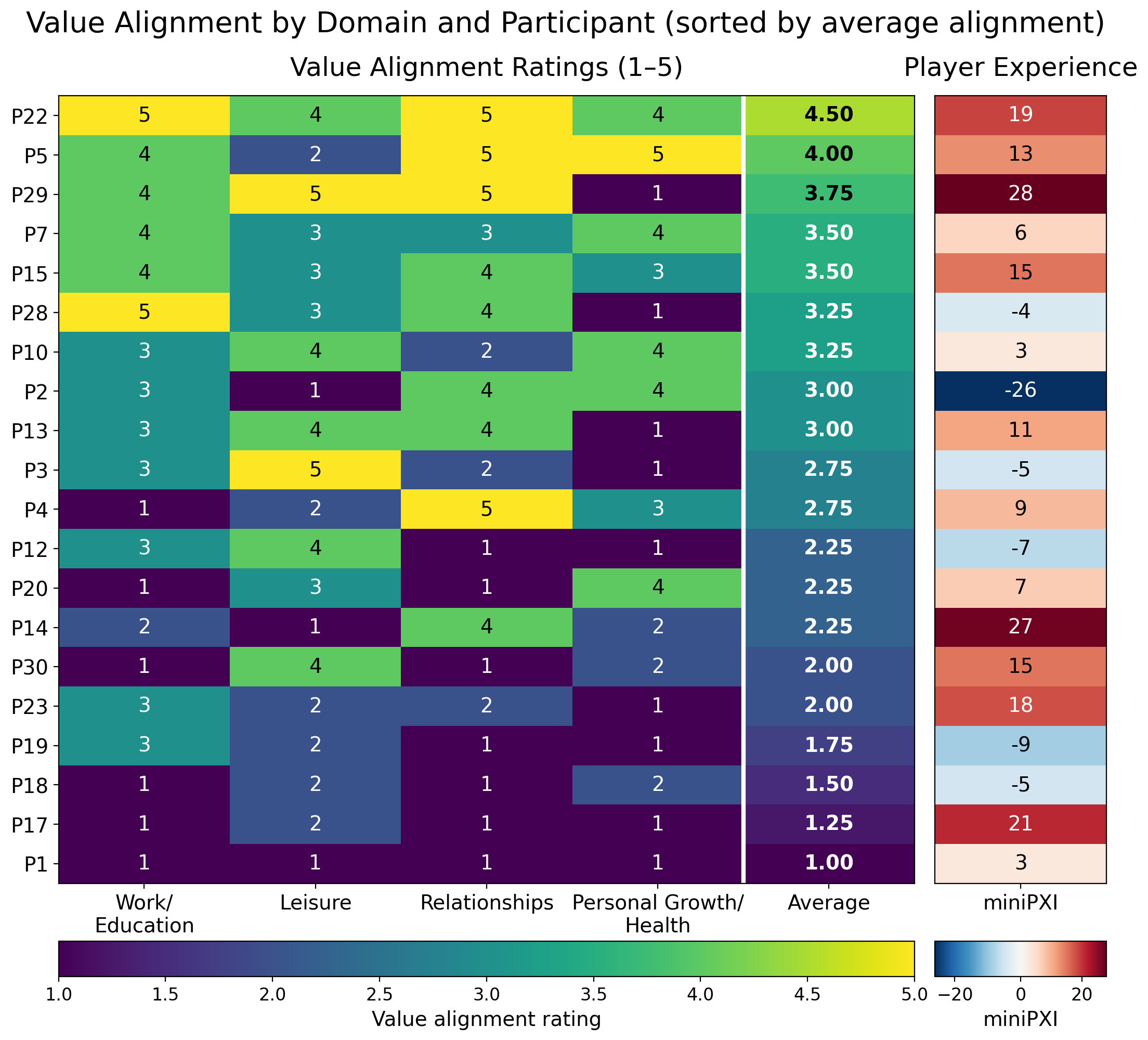}
    \caption{Participant ratings of how much the game prompted reflection on values across four domains (1--5 scale), sorted top to bottom by average value alignment. miniPXI scores, shown in the rightmost column, did not correlate to average value alignment.}
    \label{fig:heatmap}
    \Description{A heatmap of value alignment ratings for 20 participants, sorted from
highest to lowest average alignment. Columns show ratings from 1 to 5 in four life
domains (work/education, leisure, relationships, and personal growth/health), followed
by each participant's average, with a separate adjacent column showing miniPXI player
experience scores on a diverging colour scale from negative to positive. Average
alignment ranges from 4.50 (P22) down to 1.00 (P1). Personal growth/health is the
weakest domain overall, with many participants rating it 1 even when their other
domains are high. The miniPXI column shows no visible correspondence with value
alignment; for example, P14 and P17 have low alignment averages but among the highest
player experience scores, while P2 has a middling average and the lowest miniPXI score
of negative 26.}
\end{figure*}

In the exit assignment, we observed how participants connected the values they discussed in the entry assignment (see Appendix \ref{app:reflection_exercise}) to their gameplay experiences. While we noted that some participants did not believe that their player experience aligned with their values in any meaningful way (namely, P1, P17, P18, P19, and P23 did not rate any value alignment category above a Likert score of 3; see Figure \ref{fig:heatmap}), the remaining 75\% of participants were able to find a strong connection in at least one domain (domains shown in first column of Table \ref{tab:value-alignment}). 

Character arcs were the most common game element through which this occurred. This appeared to occur primarily through participants considering their own values in the context of characters’ relationships with others. In the initial assignment, the majority of participants stated that they valued depth, mutual trust, and ``stability and longevity’’ (P28) in their relationships over ``surface level'' connections that ``always feel boring, fake, and not interesting'' (P15). P28, after reading her response at the end of the study, surprised herself by writing: ``I think I am on Tifa's side of the infamous Tifa/Aeris debate. She is Cloud's childhood friend, someone who has always been there through thick and thin. Who knew a debate about FF7’s `best girl' would be what reflects my values!'' Other participants connected their values to characters’ personality traits, such as P2, who believed that ``the way the main character [of Disco Elysium] lived his life made me kind of hopeful because even the most lost of people can still make something of their lives without religion or any external validation.'' P7, who valued ``help[ing] others with their mental help if [he] notices[s] they’re sad or down,'' thought that Fallout 4 prompted reflection on how ``a lot of characters in [Fallout 4] experienced severe trauma which shows how [few] options they have in their lives'' and believed that he could ''make others feel better and welcomed in these situations.'' 

Many of the participants who played Undertale for the study connected the game's mechanics to character ideals that they valued, such as being hard working, trustworthy, and having a positive attitude. For example, P3 had written that she ``wants to be someone that respects the ideas and opinions of others while also not giving up on my own personal beliefs,'' and reflected that in \textit{Undertale}, ``the ability to spare enemies lets you stay true to your personal beliefs.'' P5 made a similar connection to valued traits through his playthrough of Disco Elysium, stating that ``[his] trust with Officer Kim allowed [P5] to explore new ideologies and uncover [the player character’s] past. It took time to gain his trust but was worth the wait.''

Finally, participants reflected on how the general experience of gaming itself connected to their values in leisure and personal growth/health. Most participants articulated desires to improve their emotional regulation and ``to find actual enjoyment'' rather than ``to simply fill time'' (P3). For example, P4 said that she considered the experience of playing a game for the study itself ``a positive mental health activity'' and that it aligned with her values around ``balance and discipline in terms of personal growth/health [and] integrating positive mental health activities in [her] schedule'' because ``[she] was only playing once a week for 45 min~ sessions [so] it felt like a healthy and balanced way to spend my time.'' On the other hand, P3 discussed how her game experience contrasted with her values around ``being able to immerse [herself] in activities without removing [her] mind from them,'' as she had a below average player experience with \textit{Undertale}: ``I was also constantly thinking about how I didn't want to play the game and instead just go to bed. I was also never able to immerse myself within the game, I was almost always zoned out.'' 

The majority of participants initially emphasized interpersonal values in work/education and relationships, such as being kind and supportive to peers, being able to learn from others, and improving social skills. However, many participants struggled to connect to these values because the games available to play in the study were single player. As P20 succinctly stated: ``[Skyrim] was about slaying dragons alone and not with others.'' P17, who had initially written about the importance of ``[being] kind towards classmates and teachers and [trying] to be helpful when needed,'' thought that ``[Outer Wilds] is kind of lonely, in a sense…you don’t really really collaborate with others. It didn’t make me think about being helpful because no one asked for help.'' Another factor that caused players to struggle to connect the game to their values was limited creativity within the bounds of the RPG genre. For example, P13 discussed how she ``talked a lot about how [she] likes to learn creatively [in her initial value assignment], but since [Spiritfarer] was a story game, it didn’t have that many creative choices.'' Similarly, P5 believed that he did not get to exercise his values around creativity ``since the game was an RPG that involved a lot of strategic thinking.''

\subsection{RQ3: What factors affect how adolescents might reflect in-situ within commercially-available single-player games?} \label{rq2}

\begin{table}[ht]
\centering
\footnotesize
\caption{Linear mixed model (LMM) predicting session-level immersion (IEQ-SF).}
\label{tab:model2-results}
\setlength{\tabcolsep}{4pt}
\begin{tabular}{lccccc}
\toprule
\textbf{Predictor} & $\boldsymbol{b}$ & $\boldsymbol{SE}$ & $\boldsymbol{df}$ & $\boldsymbol{t}$ & $\boldsymbol{p}$ \\
\midrule
Intercept                         & 3.136   & 0.123 & 41.19 & 25.401  & $<$.001*** \\
Condition (fixed)                 & $-$0.021 & 0.071 & 84.65 & $-$0.301 & .764 \\
Condition (dynamic)               & 0.076   & 0.069 & 83.66 & 1.091   & .279 \\
\textbf{Mood (within)}            & \textbf{0.357} & \textbf{0.149} & \textbf{83.75} & \textbf{2.398} & \textbf{.019*} \\
\textbf{Mood (between)}           & \textbf{0.262} & \textbf{0.104} & \textbf{18.64} & \textbf{2.522} & \textbf{.021*} \\
Session order                     & $-$0.002 & 0.017 & 85.24 & $-$0.123 & .902 \\
\textbf{Annotation rate (within)} & \textbf{$-$0.467} & \textbf{0.207} & \textbf{83.49} & \textbf{$-$2.250} & \textbf{.027*} \\
Annotation rate (between)         & $-$0.004 & 0.102 & 17.77 & $-$0.038 & .970 \\
\bottomrule
\end{tabular}
\begin{minipage}{0.95\linewidth}
\footnotesize\textit{Note.} Reference level: condition = baseline. Mood and annotation rate (notes/min) are person-mean centered: \textit{within} is a session's deviation from the participant's own mean, and \textit{between} is the participant's mean (standardized). Adding the participant-level covariates (SRIS-R, age, gender, AI attitude, and annotation style group) did not change the significance of any predictor.
\end{minipage}
\end{table}

\subsubsection{RQ3A: What participant and session level factors affected annotation quality?}

The cumulative link mixed model did not surface any significant predictors of reflection depth, including condition. Substantial variance was attributable to stable individual differences between participants (intercept variance $= 0.85$, $SD = 0.92$), exceeding session-level variance (intercept variance $= 0.24$, $SD = 0.49$), suggesting that reflection depth was shaped more by who a participant was than by the specific conditions or timing of a given session.

\subsubsection{RQ3B: What participant and session level factors affected immersion?} The linear mixed model (see Table \ref{tab:model2-results}) predicted that mood had a significant positive correlation to reported immersion both within participants ($b = 0.357, p = 0.019$) and between them ($b = 0.262, p = 0.021$), implying that participants reported lower immersion in sessions where their pre-session mood was lower than usual, and that participants with generally lower moods reported less immersive experiences overall. Additionally, annotation rate (notes taken per minute of gameplay) was predicted to have a significant negative correlation to reported immersion within participants ($b = -0.467, p = 0.027$), but not between them; in other words, taking more notes than usual in a session was associated with lower immersion, but participants who took more notes overall were not less immersed. This suggests that the finding is not explained by less immersed participants simply taking more notes, although a less absorbing session may also have prompted more notes. This finding was supported by some participant comments from the exit survey, where they discussed note-taking being ``interruptive'' (P18) to immersion and ``took [them] out of [the game] for 10 seconds or so every time'' (P19).

\subsubsection{RQ3C: What participant and session level factors affected perceived reflective utility of the provided scaffolding?} The linear mixed model did not predict any factors to significantly affect perceived reflective utility, including condition. Although participants reported slightly higher perceived reflective utility in the fixed and dynamic scaffolding conditions as compared to the baseline scaffolding condition, this was not significant.

\section{Discussion}
In our findings, we observed that adolescents' reflection during play was overwhelmingly descriptive commentary and how different groups of students displayed varying annotation behaviors (RQ1). They connected their gameplay to their personal values primarily through identification with characters (RQ2). Of the factors we examined, stable differences between participants mattered far more than anything we varied between conditions, although mood and annotation rate shaped how immersed participants felt (RQ3). In the following sections, we discuss how the findings from this study could be used to support game literacy through everyday play, contribute to adaptive reflection support for interactive media, and be used to scaffold social gameplay that adolescents frequently engage in.

\subsection{Supporting Meaning-Making through Reflection in Everyday Play}
\subsubsection{Supporting Reflection on Games as Action}

Our participants’ annotations provided a descriptive overview of what game elements adolescents attend to when playing outside of a pedagogical context. Mechanics was by far the most common theme, accounting for over a quarter of all codes (Table~\ref{tab:qual-themes-combined}); yet, mechanics were rarely interpreted, as only 12\% of mechanics codes reached dialogical reflection (R2) or above. On the other hand, we observed that annotations about narrative were often interpretive with nearly a third of these annotations reaching R2 or above.\footnote{We note, however, that the bulk of interpretive work displayed in this study was done by the Reflecter archetype; within almost every theme, Reflecters' annotations reached dialogical reflection or above far more often (see Table~\ref{tab:themes-by-archetype}). We discuss this further in Section~\ref{adapting}.}

We can view this finding in the context of \citet{apperley2013model}'s model, which differentiates between games as \textit{text} and games as \textit{action}. Namely, participants demonstrated higher-order reflection when treating the games as text, as the analysis of text is a core competency of traditional media literacy. However, participants struggled to interpret games as \textit{action}; that is, how the game's interactive affordances codified meaning. Indeed, outside of games education pedagogy, interpreting \textit{procedural rhetoric} \cite{bogost2007persuasive} (meaning from rules and systems) is rarely taught \cite{von2023multimodality}.

\textbf{Implications for game literacy pedagogy:} Directing students' attention to specific instances of games as action, without necessarily being prescriptive, may be worthy of exploration for researchers and designers seeking to support game literacy outside of classrooms. For example, we observed that R2 reflection was often prompted by elements specified in \citet{Miller_Gandhi_Whitby_Kosa_Cooper_Mekler_Iacovides_2024}'s reflective play framework. Namely, participants often \textit{questioned ambiguous stories} and \textit{tested hypotheses} on \textit{system dynamics} and \textit{explorable spaces}. Helping students explicitly identify these design elements, and then designing reflection and prompting around them, may aid students in their reflection and meaning-making.

\subsubsection{Values as a Touchpoint for Meaning-Making and Interpretation}

Beyond reflection on game mechanics, we also found participants' connections to their personal values to be particularly promising as an avenue for future exploration. Indeed, games often operate as value systems by encoding moral, social, and political priorities into their rules, reward structures, mechanics, narratives, and presentation \cite{schulzke2014simulating}. As demonstrated in Section \ref{valuept1}, participants made connections between these elements and their own values when prompted. Visual, aural, and interactive mediums -- whether through design or explicit prompting -- can cause the audience to consciously reflect on the content of the media and its relationship to their everyday life \cite{fullerton2025well}. \citet{shklovsky1917art}'s concept of \textit{defamiliarization}, for example, suggests that art forces conscious attention to habits or values that would otherwise remain unexamined. Indeed, participants surfaced values through identification with characters who embodied aspirational traits, through mechanics that represented personal beliefs, and through the experience of gaming itself. We note that these relatively short-term gaming experiences did not change participants' values, which instead likely occurs over the course of years \cite{Antognozzi_Alessandro_Sacco_2025, devasia2025would}. Rather, the combination of the game experience and the prompting gave participants an occasion to consider their values from an unfamiliar angle. This was evidenced by some participants expressing surprise at the connections they drew.

Many of the participants also emphasized values around working with others, spending time with friends, and building meaningful relationships. Simultaneously, they discussed the difficulty of connecting single-player gaming experiences with these values. However, social multiplayer games offer experiences that can touch on all of these values, as they are mediums for collaboration \cite{depping2017cooperation} and forming and enacting friendships \cite{depping2018designing}. 

\textbf{Implications for research and game literacy pedagogy: }In addition to learning to reflect upon games as action, game literacy research and pedagogy could also strive to actively point adolescent players towards reflecting upon games as sites of meaning-making; that is, as mediums where they can surface and make visible their own values. For adolescents, character arcs are likely the most accessible entry point, as relating to characters was the most common way participants surfaced their values. Literature on eudaimonic gaming experiences has also elaborated on how narrative identification with game characters can lead to deep emotional attachments \cite{bopp2019exploring} and wishful identification \cite{przybylski2012ideal}, which can be especially valuable for adolescents. Narrative-based single-player games, such as the ones used in this study, are a particularly rich medium for discussing a variety of well-developed character arcs with students.  

Future research could also explore how adolescents reflect in multiplayer gaming experiences, as sense-making and meaning-making in informal and participatory spaces is typically done socially \cite{jenkins2006fans}. While it is more difficult to collect reflections-in-action from a multiplayer experience, researchers could use methods similar to SAVEstate \cite{devasia2026savestate} to ask players to reflect during moments of pause, such as lobbies or loading screens. Value-based reflection questions which ask adolescents to briefly reflect on how they practiced values around cooperation and relationship building could be prompted at the end of the gaming session, similar to this study. This could encourage sense-making and reflective behaviors more proactively among adolescents and their peers.

Some aspects of multiplayer experiences, such as harassment \cite{waechter2023peer, kowert2020dark, beres2021don}, gender-based toxicity \cite{madden2021you, koung2025gendered}, and harmful game design elements \cite{zhang2025more}, likely come into conflict with adolescents' values. Rather than treating these elements solely as risks to be mitigated, they may themselves be productive sites for reflection. Researchers could design scaffolding that asks adolescents to mark and reflect upon the elements of an everyday multiplayer session that they perceive as positive or negative, surfacing not only whether they encounter harmful design and social dynamics, but whether they recognize them as such. For example, previous research has already explored how \textit{Roblox} is rife with malicious design patterns \cite{kou2025system}. We note that such a study would carry ethical obligations beyond those of the present work, as directing adolescents to attend closely to harassment or toxicity in their own play risks amplifying distress. However, as the majority of adolescents play socially networked multiplayer games, building these skills is imperative and worthy of future investigation. 

\begin{figure*}[h]
    \centering
    \includegraphics[width=\textwidth]{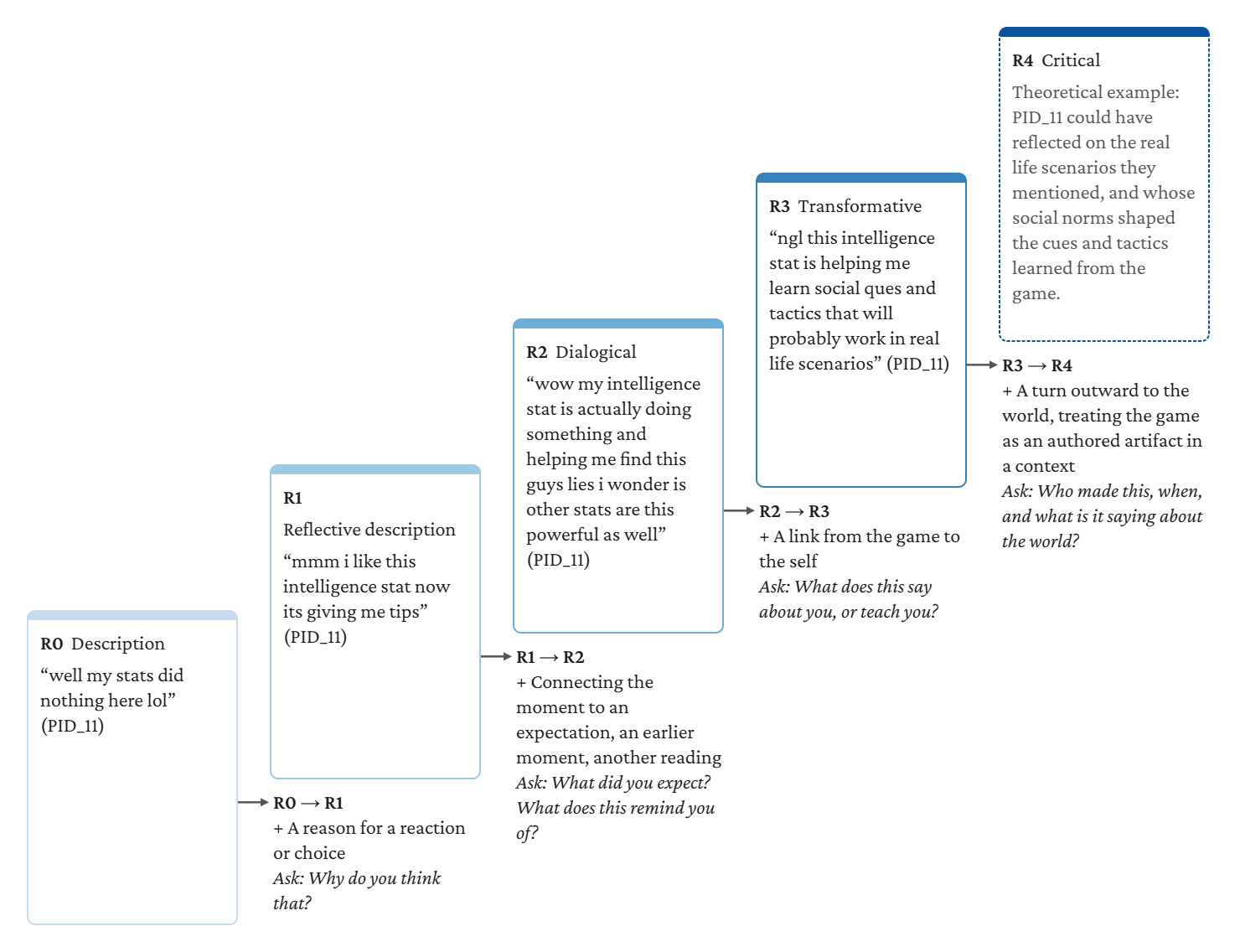}
    \caption{An illustration of how system-based prompting might be used to scaffold players' reflection-in-action.}
    \Description{A staircase of five cards rising from left to right, labeled R0 (Description), R1 (Reflective description), R2 (Dialogical), R3 (Transformative), and R4 (Critical). The R0 to R3 cards each contain an example participant annotation; the R4 card is dashed and empty. Between each pair of cards, an arrow points to a label describing what the move adds and a question that could prompt it.}
    \label{fig:scaffold_example}
\end{figure*}

\subsection{Adaptive Reflection Supports for Games}
\subsubsection{Adapting to Student Ability} \label{adapting}
As evidenced by the archetypes, participants demonstrated very different approaches to annotation and their corresponding depth of reflection. In turn, participants may have different needs and preferences for reflection support. The \textit{Reflecter} group devised R2 and higher reflections without prompting or assistance, and preferred lower levels of assistance, as evidenced by support for the fixed scaffolding (writing only) condition. Many of these participants also reported finding the dynamic scaffolding too restrictive. The \textit{Reacter} group, on the other hand, required explicit scaffolding to move beyond purely R0 description.

The differences between groups implied to us that reflection may be a participant-level skill that pre-existed study participation. Indeed, games require a baseline level of literacy -- the capability to play, interpret, and discuss what the game conveys -- to fully understand and navigate \cite{gee2003video}. This implies that ``games can be analyzed in terms of a kind of language [and] that there is a competency in using the language that is gradually acquired'' \cite{buckingham2007game}. While this competency is not necessarily captured by any of our measures, the quality of participants' reflection-in-action being strongly correlated to the depth of their reflection-on-action implied that participants who possessed this competency were able to use it effectively both during and after gameplay, regardless of condition. Our models support this reading, as variance in reflection depth was attributable far more to stable differences between participants than to differences between sessions.

\textbf{Implications for research: }We likely did not have enough participants, nor deploy the appropriate measures, to elucidate the elements of this competency. However, it is likely related to a baseline level of game literacy as well as general writing fluency. It is notable that the \textit{Reacter} group consisted primarily of younger boys, as past literature has demonstrated that adolescent girls produce more elaborated, coherent, reflective, and agentic narratives as compared to their male peers \cite{fivush2012gender, bohanek2010personal}. Age may also play a role, as the ability to draw causal and thematic connections between one's experiences and sense of self develops over the course of adolescence \cite{habermas2000getting}. We view exploring age and gender in the context of game literacy specifically as an opportunity for future research.

\subsubsection{Designing to Scaffold Players' Reflection-in-Action}

In alignment with \citet{Mekler_Iacovides_Bopp_2018}'s findings, we similarly observed that higher-order reflection (transformative or critical) was exceedingly rare in participants' reflection-in-action. The vast majority of our participants' reflection-in-action was descriptive (R0 or R1) in nature and consisted of relatively shallow commentary on mechanics and participants' own feelings. We also observed that mood played a larger role on players' reflection-in-action than we had expected in this study, as participants who were in worse moods during their session reported being less immersed, both when their mood was lower than usual and when their mood was generally lower than that of other participants. Mood did not, however, predict how deeply participants reflected. This implied to us that mood shapes the experience that participants are reflecting on, rather than their ability to reflect on it; a participant in a worse mood may be less absorbed in the game, and may therefore have less to say about it, or less patience for being asked.

\textbf{Implications for design:} For designers interested in creating systems to actively scaffold players' reflection-in-action, rule-based prompts could be calibrated to a player's reflection depth. This may be especially useful for players resembling our \textit{Reacters} and \textit{Livestreamers}. A classifier within a tool like SavePoint could detect a run of R0 and R1 annotations and surface higher-level questions; Figure \ref{fig:scaffold_example} provides an example of what this could look like. Having detected that a player's recent annotations sit at a given level, the system offers the question associated with the next level of reflection. Timing matters for a system like this as well; system-based prompting during pauses in gameplay may have helped support participants' reflection-in-action. In our adapted version of SavePoint, we limited suggestions and prompting to the beginning and end of a gaming session in an effort to not be too intrusive to participants' gameplay; however, the extent to which participants interfaced with or considered the provided suggestions was unclear, and more adaptive prompting timed to moments in play may have been more effective. For example, prompts could appear at a juncture where the system detected minimal to no key presses.

We note, however, that reflection-in-action prompting is difficult to motivate outside of research or educational contexts. Additional prompting over the game may not be well-received; past research has found that individuals must be in the right mindset to meaningfully reflect \cite{boud2013reflection}. Systems therefore need to adapt to a player's state, and not only to their reflection depth. 


\subsubsection{Designing to Scaffold Players' Reflection-on-Action}

We observed several instances of transformative and critical reflection in participants' reflection-on-action. In particular, participants demonstrated substantial connections between their game experiences and their personal values through the use of \textit{prompting} (text and AI prompts) and \textit{enhancing recall} by accessing their annotations \cite{Miller_Gandhi_Whitby_Kosa_Cooper_Mekler_Iacovides_2024}.

`Critical distance' \cite{Khaled_2018} may have aided participants in drawing these explicit connections. We observed a negative correlation between the amount of notes taken and immersion. This implied to us that the act of annotating resulted in a `distancing effect' (or \textit{Verfremdungseffekt} \cite{brecht2015alienation}), which has been discussed in game design \cite{dunne2014brechtian, Khaled_2018, Miller_Gandhi_Whitby_Kosa_Cooper_Mekler_Iacovides_2024} and other interactive forms of media such as the performing arts. This aligns with principles from \citet{Khaled_2018}'s \textit{Reflective Game Design}; namely, that ``while immersion may be desirable in the context of pure entertainment, it works against enabling us to consider our play experiences – in the moment at least – from an analytical perspective''.

\textbf{Implication for research and design:} As evidenced by the concept of critical distance, for designers and educators hoping to support reflection as an everyday practice, structured reflection-on-action is likely an easier ask of most adolescent players. Prompting for reflection-on-action could be similarly adapted by skill level. We observed that the AI interaction was instrumental in moving the \textit{Reacters} beyond purely R0 reflection, implying that AI-mediated scaffolding may be helpful for students whose reflection skills are less developed. For players like our \textit{Reacter} participants, a series of writing prompts to choose from, or suggested topics of reflection may have helped better structure their post-game reflection-on-action. If available within adolescents' infrastructures, joint media engagement with parents, teachers, and other educators familiar with the games are productive environments for scaffolded, higher-order reflection-on-action \cite{takeuchi2011new}.

However, we note that attitudes towards AI likely also play a role in adolescents' willingness to engage with such scaffolding. The groupings described in Section \ref{quant} showed us that participants' valuations of AI remained relatively stable throughout the study; only one participant reported worse attitudes, while two participants reported more neutral attitudes. This indicated to us that SavePoint's system failures likely had little effect on participants' valuations of AI, but rather, their own belief systems affected how willing they were to interact with it at all. While scaffolding is a promising means through which AI can foster higher-order reflection and thinking skills \cite{yatani2024ai}, our participants' concerns reinforce that technology is not value-neutral \cite{hendryValueSensitiveDesign2026}. Further, adolescents bring their own experiences, perspectives, and values about technology to the table \cite{landesman2026ai}. Indeed, recent work has documented that American adolescents believe AI should be refused or limited in certain use cases \cite{walker2026should}. As such, designers of AI-enabled reflection tools must respect adolescents as critical consumers of technology, including their values about AI. In other words, AI-enabled interactions should not be enforced, and adolescents should be able to choose the level of scaffolding they wish to engage with for their reflections.

\section{Limitations} \label{limitations}
There are several limitations to this work. First, the games explored in this study were limited to a specific genre that the authors were familiar with for ease of analysis, but were not the preferred genre of several participants. Furthermore, the games were single player, and we were unable to investigate how adolescents might connect to values around socializing and working with others. While the majority of the games were of the same genre (narrative-based single-player games), they each have diverse mechanics, and comparisons between them may be difficult to make. Due to the means of recruitment, the children in this study likely represent a more privileged demographic. Additionally, parents acted as gatekeepers \cite{coyne2010accessing} for recruitment; that is, children whose parents do not support their gaming habits likely did not sign them up for the study. As these children have less opportunity for joint media engagement, making scaffolding for critical reflection available to this population is imperative, but not addressed within this study. Connectivity failures with the Gemini API caused the chatbot to fail partway in 18/39 sessions, meaning that we could not collect as many complete participant responses as we had intended. While attitudes towards AI were generally low in this study, we do not know how technical failures might have affected results. Finally, to limit participant burden, we used a subscale of the SRIS-R outside the context of the full scale \cite{banner2024reliability}; while it was not a significant predictor in any of our models, we note that its usage outside of the complete scale may be unrepresentative.  

\section{Conclusion \& Future Work}

In this work, we explored how adolescents reflected in and on everyday single-player games. We used the SAVEstate method and its associated tool to collect annotations and post-game reflections from 22 teenage participants. We found that the quality of players' reflection-in-action was strongly correlated to the depth of reflection-on-action, implying that reflection was a participant-level skill. We also surfaced quantitative findings around how mood and annotation frequency significantly correlated to immersion (positively and negatively, respectively), and qualitative findings around how participants connected games to their personal values. We discuss how the findings from this study could be used to create AI-enabled and adaptive reflection supports for adolescents at different skill-levels, as well as how reflection can be supported through social gameplay and other interactive mediums.

In our own future work, we intend to create social opportunities for adolescents to reflect on games together through `game book clubs' hosted in libraries and educational spaces and use similar methods to collect participants' individual and social reflections as they play several games together over an extended period of time. Through this process, we also intend to create and distribute curricula that educators can use to run game book clubs for their own students. 

We conclude by joining previous scholars in calling for more attention on developing and scaffolding adolescents' game literacy, especially in learning settings \cite{steinkuehler2007massively, von2023multimodality, beavis2012video}. As \citet{fullerton2025well} point out, ``whether [reflection] is between a reader and a film, a reader and a poem, or a reader and a game, there is the opportunity for meaning to be made, shared, and valued.'' 

\section{Generative AI Usage Disclosure}
Generative AI tools were used in the data analysis and manuscript preparation steps of this research project. Specifically, Claude Opus 5 was used for the quantitative analysis described in Section \ref{quant}; namely, for scripting code for summary statistics of participants' annotation data, for writing the code for the cumulative link mixed model and the linear mixed models, and for performing k-means clustering. We also used it to generate code for the figures and corresponding alt text, format the Latex code for the tables, and create appendices in the manuscript. Finally, we used it to format the publication-ready version of this document, including correcting errors in the bibliography file. In all cases, AI-generated output was carefully reviewed, validated, and revised by the authors. 

\section{Acknowledgments}
This work was partly supported by JST ASPIRE for Top Scientists (Grant number: JPMJAP2405) and by funding from foundry10. 

\bibliographystyle{ACM-Reference-Format}
\bibliography{sample-base}

\appendix
\clearpage

\section{Methods Appendix} 
\subsection{Preapproved List of Games for Study} \label{app:game_selection_pool}

\noindent The games available to participants for this study were predetermined by the first author (see Table \ref{tab:approved-games}). We focused on narrative-driven single-player games, as prior research has identified stories, characters, and emotionally challenging moments of single-player games as rich venues for reflection \cite{bopp2016negative, Daneels_Bowman_Possler_Mekler_2021}. We also selected games that were relatively popular and available on Steam so that participants could play on their own computers as they would during everyday play. The majority of the games were rated Teen, and games rated Mature (17+) required additional parental consent. Finally, the first and second author were familiar with all of the games, which facilitated coding for annotations that referred to specific characters, events, and mechanics without additional context. Within these criteria, we included a range of genres (e.g., exploration in \textit{Outer Wilds}, platforming in \textit{Celeste}, and turn-based combat in \textit{Final Fantasy}) so that participants could choose a game that suited their own preferences.

\begin{table*}[!tp]
\caption{List of approved games for Summer Playing study.}
\label{tab:approved-games}
\Description{Table of the eighteen approved games or game groups, listing a description, genre, themes, and playtime in hours for each. Fourteen are listed for all ages, and four are rated M: Disco Elysium, The Walking Dead, Fallout 4, and The Elder Scrolls V: Skyrim.}
\footnotesize
\setlength{\tabcolsep}{4pt}
\renewcommand{\arraystretch}{1.08}
\begin{tabular}{@{}>{\raggedright\arraybackslash}p{88pt}
                  >{\raggedright\arraybackslash}p{190pt}
                  >{\raggedright\arraybackslash}p{66pt}
                  >{\raggedright\arraybackslash}p{88pt}
                  >{\raggedright\arraybackslash}p{42pt}@{}}
\toprule
\textbf{Game} & \textbf{Description} & \textbf{Genre} & \textbf{Themes} & \textbf{Playtime (hours)}\\
\midrule
\multicolumn{5}{@{}l}{\textbf{For all ages}}\\
\addlinespace[2pt]
Celeste & A precision platformer about climbing a mountain while overcoming internal struggles. & Platformer & Mental health, self-discovery, perseverance & 8--10\textsuperscript{a}\\
Life is Strange (Complete Season) & A choice-driven narrative adventure about a photography student who discovers she can rewind time. & Graphic Adventure & Nostalgia, consequence, friendship, fate & 10--12\\
Spiritfarer & A cozy management game about building a boat to care for spirits before releasing them into the afterlife. & Cozy Management Sim/Sandbox & Grief, letting go, empathy, legacy & 25--30\\
Outer Wilds & An open-world space exploration mystery where you piece together clues about a mysterious solar system. & Exploration / Puzzle & Curiosity, cosmic dread, mortality, discovery & 15--20\\
Return of the Obra Dinn & A first-person deductive reasoning puzzle game where you use a magical pocketwatch to determine the fates of a ghost ship's crew. & Detective / Puzzle & Logic, mortality, historical tragedy, greed & 8--10\\
Undertale & A subverted, charming RPG where you control a human child fallen into an underground world of monsters. & RPG / Bullet Hell & Choice, morality, subversion, friendship & 6--8\\
Portal 2 & Physics-defying puzzle-platformer utilizing portal mechanics, wrapped in a deeply witty narrative. & Puzzle-Platformer & Artificial intelligence, human hubris, legacy & 8--10\\
ANY of Final Fantasy I--IV (Pixel Remasters) & Re-mastered 2D editions of the foundational entries in the legendary Japanese RPG franchise. & JRPG & Good vs.\ evil, destiny, heroism, sacrifice & 15--25 (per game)\\
Final Fantasy VII (Original) & The iconic RPG masterpiece following an eco-terrorist mercenary fighting a mega-corporation and an existential threat. & JRPG & Environmentalism, identity, grief, corporate greed & 35--40\\
Final Fantasy VIII & A cinematic RPG centering around a group of young mercenaries caught in a global conflict crossing time. & JRPG & Love, isolation, childhood trauma, fate & 40--45\\
Final Fantasy IX & A nostalgic return to classic high-fantasy roots following a theatrical thief and a runaway princess. & JRPG & Existentialism, identity, mortality, family & 40--45\\
Final Fantasy X & A poignant, fully voiced journey of a star athlete transported to a dying world burdened by a cycle of religious sacrifice. & JRPG & Religion, fatherhood, sacrifice, forbidden love & 45--50\\
Chrono Trigger & A legendary, fast-paced time-travel RPG tracking a group of heroes trying to prevent a global apocalypse across eras. & JRPG & Time travel, friendship, consequence, legacy & 25--30\\
Sea of Stars & A vibrant, modern retro-inspired RPG following two Children of the Solstice leveraging sun and moon magic. & JRPG & Friendship, destiny, balance, legacy & 20--25\\
\midrule
\multicolumn{5}{@{}l}{\textbf{Rated M (17+, or with signed parental approval)}}\\
\addlinespace[2pt]
Disco Elysium & A groundbreaking, text-heavy detective RPG where your traits dictate your thoughts, set in a politically fractured city. & RPG & Political ideology, addiction, regret, societal decay & 30--35\\
The Walking Dead & A tense, deeply emotional episodic adventure focused on keeping a young girl safe during a zombie apocalypse. & Graphic Adventure & Fatherhood, survival, morality, human nature & 10--12\\
Fallout 4 & An open-world action RPG set in the post-apocalyptic ruins of Boston, focusing on survival and base-building. & Action RPG & Nuclear devastation, paranoia, technology, family & 30--35\\
The Elder Scrolls V: Skyrim & A massive, open-world fantasy sandbox tracking the chosen ``Dragonborn'' across a Nordic kingdom on the brink of civil war. & Action RPG & Freedom, power, ancient prophecy, political conflict & 35--40\\
\bottomrule
\multicolumn{5}{@{}l}{\textsuperscript{a}The game is very difficult; playtime may vary.}
\end{tabular}
\end{table*}

\subsection{SavePoint Conditions} \label{conditions}
\noindent This appendix describes the rationale and differences behind the SavePoint conditions.

The interaction between participants, their game of choice, and SavePoint was intended to support the three roles \citet{slovak2017reflective} outlined for the \textit{explicit components} (``re-structuring/shaping the experiences of learners through tasks or specific `tools' to scaffold reflection'') of a technology-mediated interaction: 
\begin{itemize}
    \item \textit{Role 1: Generate emotional/interpersonal experiences}. \citet{slovak2017reflective} directly suggest that interactive media or games may be able to facilitate such experiences. We specifically selected narrative-based single-player games for participants to play as they are generally agreed upon to elicit emotional experiences \cite{bopp2016negative} rich for reflection. 
    \item \textit{Role 2: Appropriate the naturally occurring experiences}. By enabling participants to annotate in-situ, all conditions of SavePoint provide participants with ``in-the-moment scaffolding'' \cite{slovak2017reflective} for gaming, an everyday hobby for the majority of participants in this study. Additionally, their experiences are ``[made] available for reflection later (e.g., video recording)'' by ``collect[ing] traces that create `time-windows' into the experience for future reflection'' \cite{slovak2017reflective}.
    \item \textit{Role 3: Directly scaffold the reflection process}. Depending on participant condition, our adaptation of SavePoint \cite{devasia2026savestate} ``embed[s] the reflection scaffolding into the experience itself'' \cite{slovak2017reflective} by providing participants with explicit pre- and post-game supports for reflection. In all conditions, SavePoint also supports users through a desktop overlay that makes their ongoing reflection constantly visible to them. 
\end{itemize}

\begin{figure*}[!tp]
    \centering
    \includegraphics[width=0.58\textwidth]{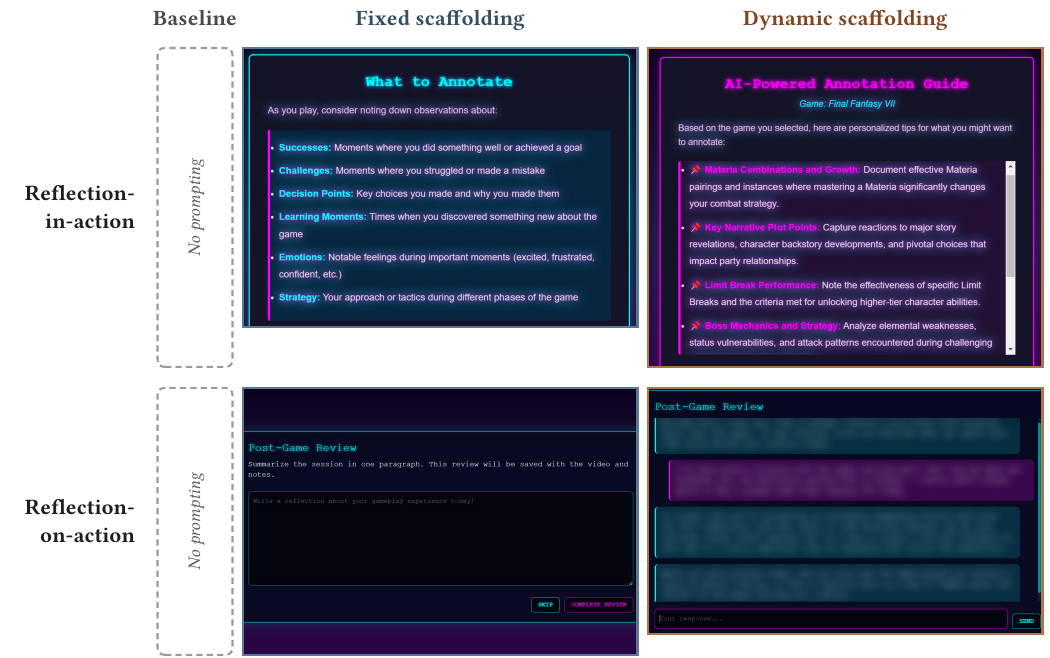}
    \caption{The differences in SavePoint's interface by participant condition.}
    \Description{A grid of SavePoint interface screenshots with one column per condition and one row per phase. The baseline condition shows no prompting in either phase. For reflection-in-action, the fixed condition shows a ``What to Annotate'' list covering successes, challenges, decision points, learning moments, emotions, and strategy, and the dynamic condition shows an ``AI-Powered Annotation Guide'' with suggestions specific to Final Fantasy VII. For reflection-on-action, the fixed condition shows a text box asking for a one-paragraph summary of the session, and the dynamic condition shows a chat window for a conversation with the AI.}
    \label{fig:screenshots_appendix}
\end{figure*}

\subsection{AI Interaction Design} \label{ai_design}
 This interaction used the Gemini 3 Flash model API and was designed around a four-phase protocol based on \citet{Fleck_Fitzpatrick_2010}'s levels of reflection:
\begin{enumerate}
    \item Asking participant to describe what they did in their session (\citet{Fleck_Fitzpatrick_2010}'s R0 and R1 levels of reflection) and what motivated their gameplay (exploring intrinsic/extrinsic motivation as per Organismic Integration Theory \cite{pelletier2023organismic}). 
    \item Asking participant how they interacted with game mechanics, feedback systems, and how they responded to the narrative (\citet{Fleck_Fitzpatrick_2010}'s R2 level of reflection).
    \item Asking participant if they learned anything, changed their approach, or had any moments of epiphany while playing (exploring endo-game transformation \cite{Whitby_Iacovides_Deterding_2023}).
    \item Asking participant what was most meaningful or valuable about their gaming experience and how it connects to their broader life (exploring exo-game realizations \cite{Whitby_Iacovides_Deterding_2023}).
\end{enumerate}

\subsection{Study Procedures}
\begin{figure*}[!tp]
    \centering
    \includegraphics[width=0.62\textwidth]{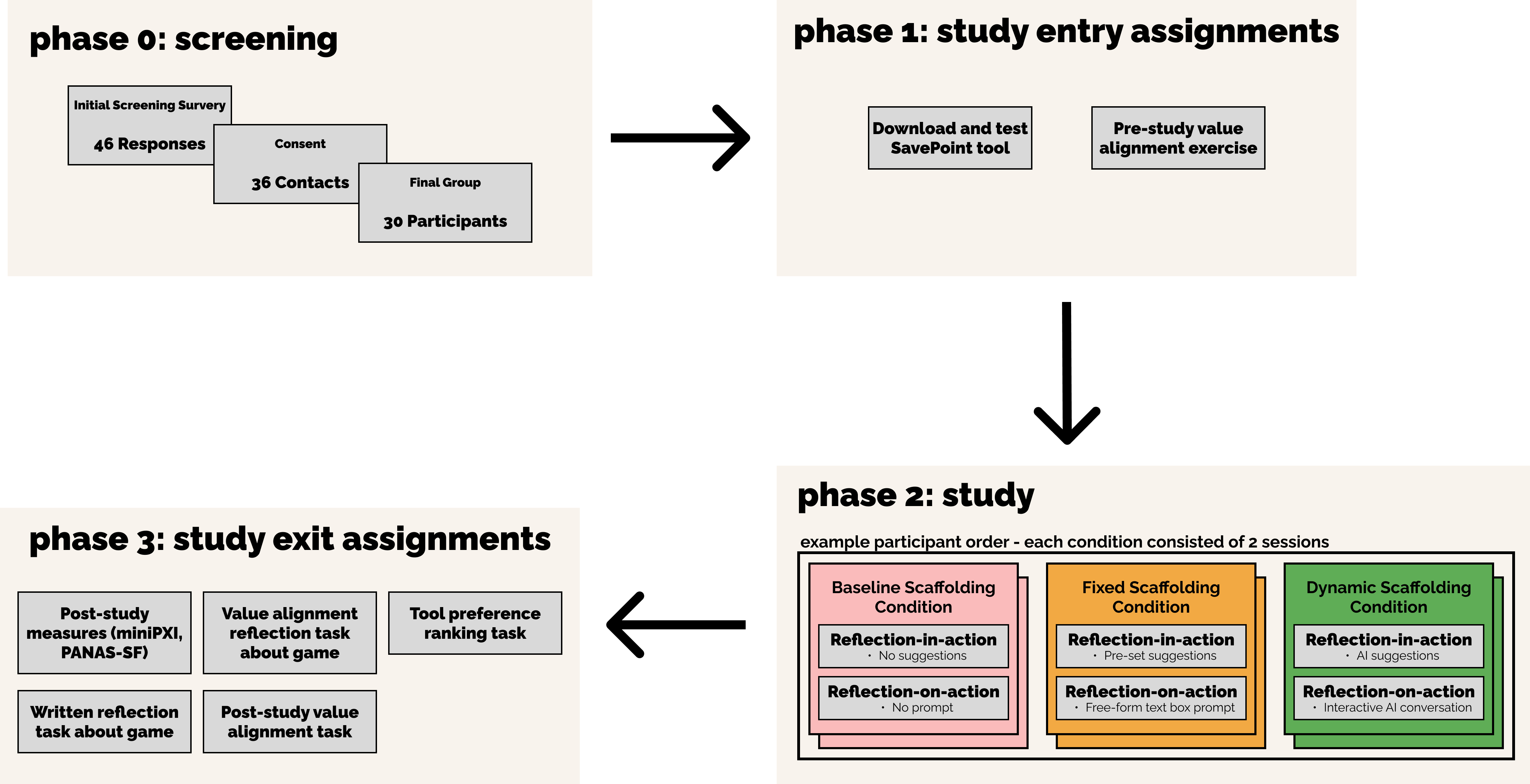}
    \caption{A flowchart of the study procedures implemented in each phase.}
    \Description{A flowchart of four study phases connected by arrows. Phase 0, screening: 46 responses to the initial screening survey, 36 contacts for consent, and a final group of 30 participants. Phase 1, study entry assignments: download and test the SavePoint tool, and complete the pre-study value alignment exercise. Phase 2, study: an example participant order of the baseline, fixed, and dynamic scaffolding conditions, each consisting of two sessions. Baseline has no suggestions and no prompt; fixed has pre-set suggestions and a free-form text box prompt; dynamic has AI suggestions and an interactive AI conversation. Phase 3, study exit assignments: post-study measures (miniPXI and PANAS-SF), a value alignment reflection task about the game, a tool preference ranking task, a written reflection task about the game, and a post-study value alignment task.}
    \label{study_procedures}
\end{figure*}

Figure~\ref{study_procedures} shows the study procedures implemented in each phase.

\subsection{Screening} \label{screening_appendix}
Table~\ref{screening_scores} presents scores from the instruments administered in the screening survey.

\begin{table}[!htbp]
\centering
\caption{Scores from the SRIS-R, IGDT-10, and PANAS-SF instruments administered in the screening survey. The PANAS-SF was additionally administered after the study.}
\label{screening_scores}
\Description{Distributions of screening and exit instrument scores, each shown as a
range, mean, standard deviation, and a small inline histogram. SRIS-R self-reflection
ranges 21 to 41 with mean 32.43 and standard deviation 5.24. IGDT-10 ranges 0 to 9 with
mean 1.23 and standard deviation 1.92, heavily concentrated at the low end; scores above
5 indicate clinical-range symptoms. Pre-study PANAS-SF positive affect ranges 12 to 50
with mean 32.27, and negative affect ranges 10 to 34 with mean 19.97. Post-study
positive affect ranges 13 to 47 with mean 30.20, and negative affect ranges 12 to 33
with mean 21.40, indicating a slight decrease in positive affect and slight increase in
negative affect across the study.}
\small
\setlength{\tabcolsep}{4pt}
\begin{tabular}{llr}
\toprule
\textbf{Covariates} & \multicolumn{2}{l}{\textbf{Distribution}} \\
\midrule
\rowcolor{gray!12}
\multicolumn{3}{l}{\textit{Trait Reflection (SRIS-R scale)}} \\
Self-Reflection & [21, 41], $\mu$=32.43, $\sigma$=5.24 & \sparkhist{0.14,0.57,0.57,0.71,0.86,1.0,0.43} \\
\addlinespace[4pt]
\rowcolor{gray!12}
\multicolumn{3}{l}{\textit{Gaming Disorder}} \\
IGDT-10\textsuperscript{a} & [0, 9], $\mu$=1.23, $\sigma$=1.92 & \sparkhist{1.0,0.57,0.21,0.21,0,0.07,0,0,0,0.07} \\
\addlinespace[4pt]
\rowcolor{gray!12}
\multicolumn{3}{l}{\textit{Emotional Wellbeing (Pre-Study)}} \\
Positive Affect (PANAS-SF) & [12, 50], $\mu$=32.27, $\sigma$=8.40 & \sparkhist{0.1,0.3,0.5,0.6,1.0,0.2,0.3} \\
Negative Affect (PANAS-SF) & [10, 34], $\mu$=19.97, $\sigma$=6.61 & \sparkhist{1.0,0.43,1.0,0.71,0.43,0.57,0.14} \\
\addlinespace[4pt]
\rowcolor{gray!12}
\multicolumn{3}{l}{\textit{Emotional Wellbeing (Post-Study)}} \\
Positive Affect (PANAS-SF) & [13, 47], $\mu$=30.20, $\sigma$=8.24 & \sparkhist{0.12,0.62,0.12,0.38,1,0.12,0.12} \\
Negative Affect (PANAS-SF) & [12, 33], $\mu$=21.40, $\sigma$=5.22 & \sparkhist{0.2,0.8,1,0.4,1,0.4,0.2} \\
\bottomrule
\multicolumn{3}{l}{\footnotesize \textsuperscript{a}Scores $>$5 indicate clinical-range gaming disorder symptoms.}
\end{tabular}
\end{table}

\subsection{Study Entry Assignment: Value Alignment Exercise}
\label{app:reflection_exercise}

\noindent This appendix presents the complete text and structure of the survey instrument administered to participants during the reflection exercise. Mandatory questions are denoted with an asterisk (*).

\subsubsection{Part 1 -- Identifying your values}
To begin with, write down your values in the four domains of life listed below. Not everyone has the same values, and this is not a test to see whether you have the ``correct'' ones. Think about your general life directions, rather than specific goals. There may be values that overlap; for example, if you value studying psychology, that may come under both Education and Personal Growth.

As you write your values, consider: What would you value if there were nothing in your way, nothing stopping you? What's important? What do you care about? And what you would like to work towards? Your value should not be a specific goal, but instead should reflect a way you would like to live your life over time. For example, to get into college might be a goal; to be an involved and interested learner of the world might be the underlying value. 

\textit{Note! Make sure they are your values, not anyone else's. It is your personal values that are important!}

\begin{itemize}
    \item \textbf{Work/Education:}  \\
    Refers to your workplace and career, education and knowledge, and skills development. (This may include volunteering and other forms of unpaid work). How do you want to be towards your bosses, customers or clients (work), or your fellow students and teachers (education)? What personal qualities do you want to bring to your work? What skills do you want to develop?
    
    \item \textbf{Leisure:}  \\
    Refers to how you play, relax, stimulate, or enjoy yourself; your hobbies or other activities for rest, recreation, fun and creativity.
    
    \item \textbf{Relationships:}  \\
    Refers to intimacy, closeness, friendship and bonding in your life. This domain of your life includes relationships with your friends, parents, siblings, romantic partners, fellow students, and other social contacts. What sort of relationships do you want to build? How do you want to be in these relationships? What personal qualities do you want to develop?
    
    \item \textbf{Personal Growth/Health:}  \\
    Refers to your ongoing development as a human being. This may include organized religion, personal expressions of spirituality, physical health and well-being, developing life skills, engaging in self-care to promote positive mental health.
\end{itemize}

\subsubsection{Part 2 -- Technology and your values}
Given the values you identified in each domain, please evaluate how much each of the following technologies helps/harms you in living by your values. Rank them on a scale of 1--7 using the matrix below.

\subsubsection*{Likert Scale Key}
\begin{itemize}[label={}]
    \item \textbf{1:} This technology makes me lose touch with my values in this area.
    \item \textbf{4:} I don't feel like this technology helps or harms my ability to live by my values.
    \item \textbf{7:} This technology helps me live fully by my values in this area.
\end{itemize}

\begin{enumerate}[label=\textbf{\arabic*.}]
    \item \textbf{How do the following technologies help/harm you in living by your values in work/education? *} 
    \item \textbf{How do the following technologies help/harm you in living by your values in leisure/recreation? *}
    \item \textbf{How do the following technologies help/harm you in living by your values in personal growth/health? *}
    \item \textbf{How do the following technologies help/harm you in living by your values in relationships with family and friends? *}
\end{enumerate}

\begin{table}[H]
\caption{Participants were asked to rank each technology on a Likert scale from 1-7 on how much they believed each technology helped or harm their values in questions 1-4.}
\label{tab:likert-matrix}
\Description{A blank response matrix showing the structure of survey questions 1 through
4. Three rows list the technology items: social media, games, and AI. Seven columns
provide a Likert response scale from 1, labelled harm, through 4, labelled neutral, to
7, labelled help. Each cell contains an empty checkbox for participants to select one
rating per technology.}
\footnotesize
\setlength{\tabcolsep}{4pt}
\begin{tabular}{@{}l*{7}{c}@{}}
\toprule
\textbf{Technology} & \textbf{1} & \textbf{2} & \textbf{3} & \textbf{4} & \textbf{5} & \textbf{6} & \textbf{7}\\
 & (Harm) & & & (Neutral) & & & (Help)\\
\midrule
Social media & $\square$ & $\square$ & $\square$ & $\square$ & $\square$ & $\square$ & $\square$\\
Games        & $\square$ & $\square$ & $\square$ & $\square$ & $\square$ & $\square$ & $\square$\\
AI           & $\square$ & $\square$ & $\square$ & $\square$ & $\square$ & $\square$ & $\square$\\
\bottomrule
\end{tabular}
\end{table}

\section{Analysis Appendix}
\subsection{Deductive Coding Schema} \label{deductive_appendix}
Table~\ref{tab:fleck-fitzpatrick} presents the deductive codes used in this study.

\begin{table*}[!tp]
\caption{Levels of reflection based on Fleck and Fitzpatrick (2010), with corresponding deductive codes used in this study.}
\label{tab:fleck-fitzpatrick}
\Description{The five-level reflection coding schema adapted from Fleck and Fitzpatrick
(2010). R0, Revisiting, is description of events without elaboration and is not
reflective. R1, Reflective Description, includes justification or reasons but remains
reportive, with no alternate explanations explored; keywords include ``because'' and
``it seems like.'' R2, Dialogic Reflection, involves looking for relationships between
pieces of experience, cycles of interpreting and questioning, and consideration of
different explanations or points of view. R3, Transformative Reflection, involves
revisiting an event with intent to reorganize or act differently, challenging personal
assumptions and leading to a change in practice or understanding. R4, Critical
Reflection, takes social and ethical issues into consideration and addresses the wider
picture.}
\small
\renewcommand{\arraystretch}{1.1}
\begin{tabular}{@{}l>{\raggedright\arraybackslash}p{120pt}>{\raggedright\arraybackslash}p{330pt}@{}}
\toprule
\textbf{Code} & \textbf{Level} & \textbf{Description}\\
\midrule
R0 & Revisiting & Description or statement about events without further elaboration or explanation. Not reflective. Could constitute basic reaction; does not include interpretation of events.\\
\addlinespace
R1 & Reflective Description: Revisiting with Explanation & Description including justification or reasons for action or interpretation, but in a reportive or descriptive way. No alternate explanations explored, limited analysis, and no change of perspective. Keywords are ``because'' or ``it seems like.''\\
\addlinespace
R2 & Dialogic Reflection: Exploring Relationships & A different level of thinking about experience. Looking for relationships between pieces of experience or knowledge; evidence of cycles of interpreting and questioning; consideration of different explanations, hypotheses, and other points of view. Primarily constitutes linking different pieces of information or revising previous reflections.\\
\addlinespace
R3 & Transformative Reflection: Fundamental Change & Revisiting an event or piece of knowledge with intent to reorganize and/or do something differently. Asking of fundamental questions and challenging personal assumptions, leading to a change in practice or understanding.\\
\addlinespace
R4 & Critical Reflection: Wider Implications & Social and ethical issues are taken into consideration. Generally considering the much wider picture.\\
\bottomrule
\end{tabular}
\end{table*}

\section{Findings Appendix}\label{findings_figures}

\begin{figure*}[!tp]
    \centering
    \includegraphics[width=0.6\linewidth]{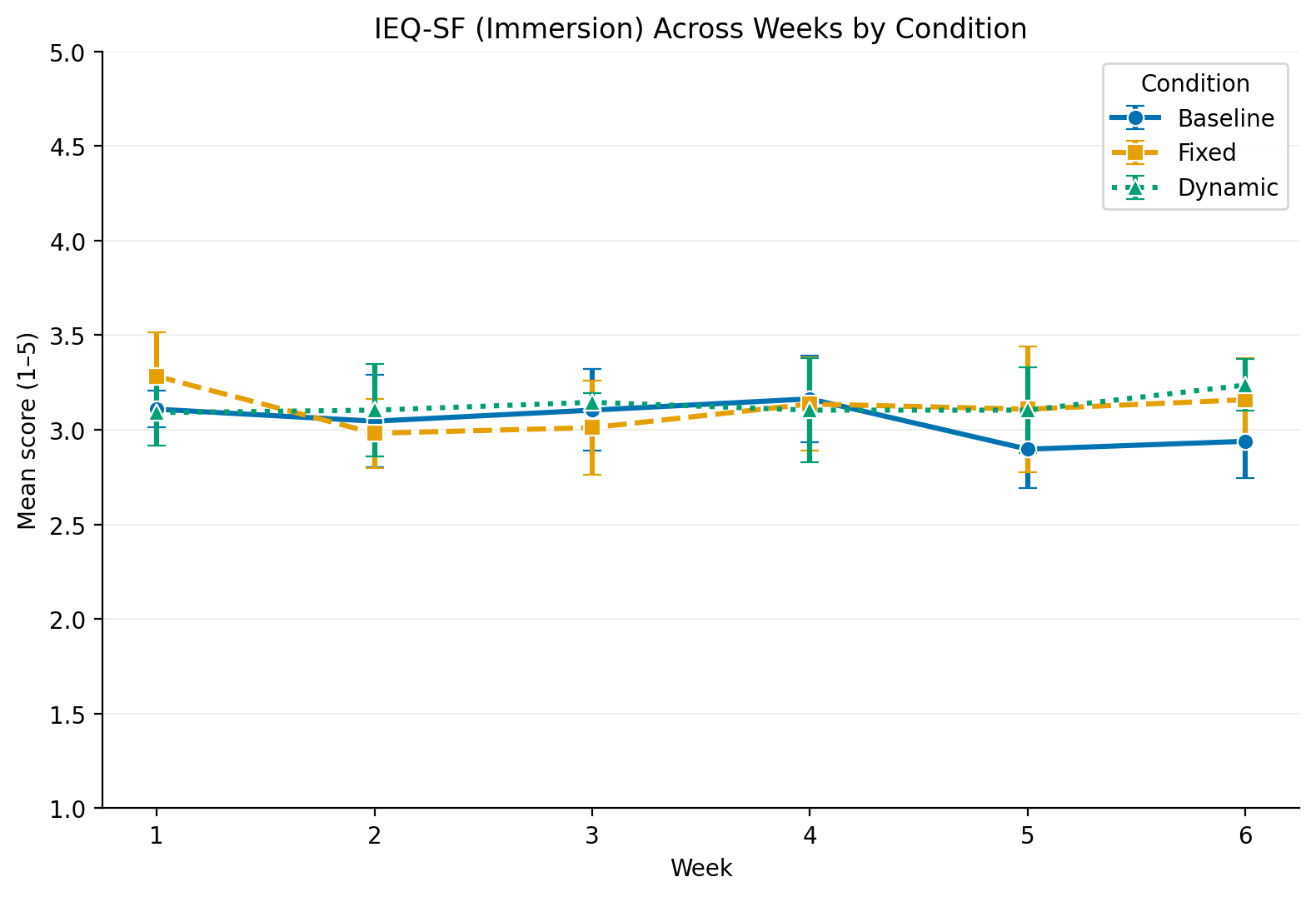}
    \caption{IEQ-SF scores by week and condition. Immersion did not vary significantly across week or condition, remaining fairly consistent across the study.}
    \Description{Line graph of mean IEQ-SF immersion scores across the six study weeks,
with separate lines for the baseline, fixed, and dynamic scaffolding conditions and error bars
showing standard error. All three lines remain between roughly 2.9 and 3.3 on the 1--5
scale across all weeks, crossing one another repeatedly with overlapping error bars. No
condition shows a consistent advantage and no clear trend appears over time.}
    \label{fig:ieq_sf}
\end{figure*}

\begin{figure*}[!tp]
    \centering
    \includegraphics[width=\linewidth]{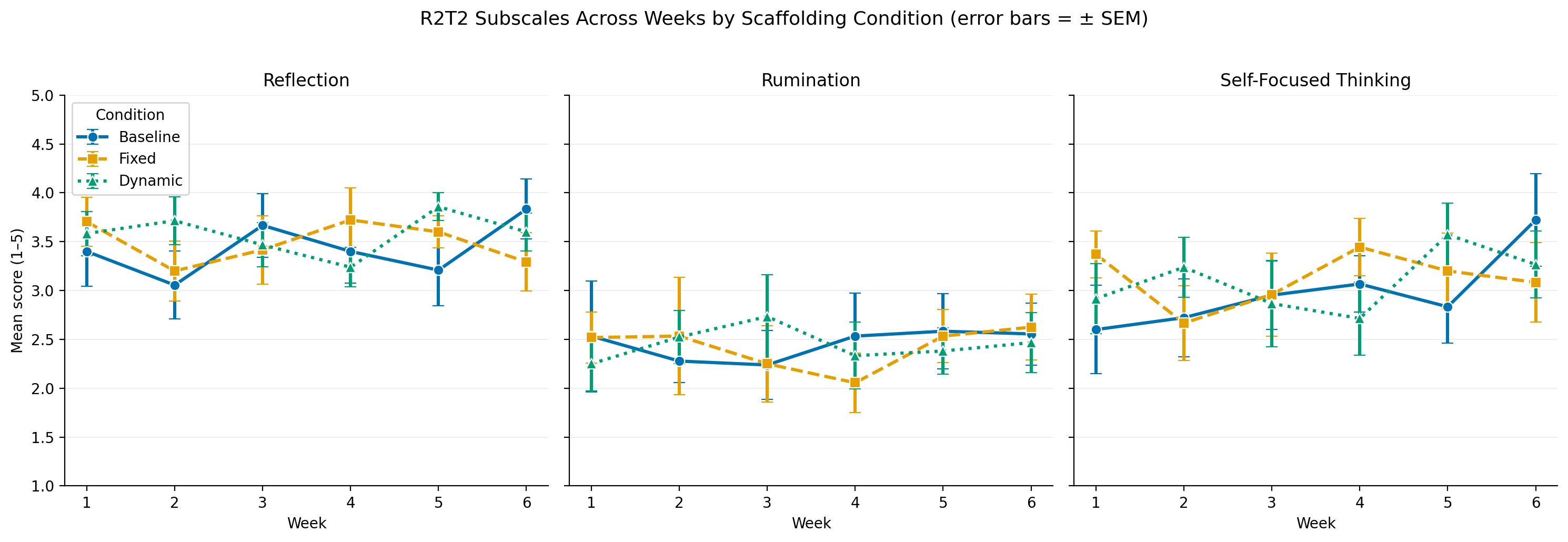}
    \caption{R2T2 subscales by week and condition. Rumination scores were relatively low across all conditions. Reflection stayed constant across time and condition, while self-focused thinking increased slightly.}
    \label{fig:r2t2_subscales}
    \Description{Three side-by-side line graphs showing mean R2T2 subscale scores across
six study weeks, separately for the baseline, fixed, and dynamic scaffolding conditions.
Reflection scores are highest, ranging roughly 3.0 to 3.9; Self-Focused Thinking is
intermediate at roughly 2.6 to 3.7; Rumination is consistently lowest at roughly 2.0 to
2.7. Within each subscale the three condition lines cross repeatedly with overlapping
error bars, showing no consistent condition differences.}
\end{figure*}

Tables~\ref{tab:qual-themes-combined}--\ref{tab:examples-rcode} present the distribution of annotation themes and example annotations. Figures~\ref{fig:ieq_sf} and~\ref{fig:r2t2_subscales} present IEQ-SF and R2T2 scores by week and condition.

\begin{table*}[!tp]
\caption{Distribution of qualitative annotation themes across reflection levels (R0--R4), with an example annotation for each theme. Cell values show \textit{count (\% of that reflection level's tags)}. Row totals show each theme's count and share of all 2,638 codes; column totals show each reflection level's count and share of all annotations. A single annotation could be tagged with multiple themes, so counts exceed the number of coded annotations ($N = 2{,}325$). Participants most frequently annotated on game mechanics when reflecting-in-action.}
\label{tab:qual-themes-combined}
\Description{Cross-tabulation of thirteen qualitative annotation themes against
reflection levels R0 through R4, with counts, column percentages, row totals, and an
example annotation per theme. Mechanics is the most common theme at 699 tags (26.5
percent of all 2,638 codes), followed by Affective (324), Exploration (301), Narrative
(285), Progression (254), and Character (249). Less common themes are Addressing 3rd
Party (190), Visuals (90), UI/UX (87), Planning (70), Audio (40), Controls (29), and
Social (20). Column totals show 1,503 tags at R0 (57.0 percent), 801 at R1 (30.4
percent), 327 at R2 (12.4 percent), 3 at R3 (0.1 percent), and 4 at R4 (0.2 percent).
Themes differ in how they distribute across levels: Narrative accounts for only 6.1
percent of R0 tags but 26.0 percent of R2 tags and 75 percent of R4 tags, whereas
Affective accounts for 19.2 percent of R0 tags but only 1.8 percent of R2 tags, and
Addressing 3rd Party for 11.3 percent of R0 tags but 0.3 percent of R2 tags. Because a
single annotation could carry multiple theme tags, total tags exceed the 2,325 coded
annotations.}
\scriptsize
\setlength{\tabcolsep}{4pt}
\renewcommand{\arraystretch}{1.1}
\begin{tabular}{@{}l*{6}{r}>{\raggedright\arraybackslash}p{178pt}@{}}
\toprule
\textbf{Theme} & \textbf{R0} & \textbf{R1} & \textbf{R2} & \textbf{R3} & \textbf{R4} & \textbf{Total} & \textbf{Example Annotation}\\
\midrule
Mechanics & 349 (23.2\%) & 266 (33.2\%) & 83 (25.4\%) & 1 (33.3\%) & 0 (0.0\%) & 699 (26.5\%) & ``internal empire provides insight on the feeling towards the woman'' (PID\_5)\\
Affective & 289 (19.2\%) & 28 (3.5\%) & 6 (1.8\%) & 1 (33.3\%) & 0 (0.0\%) & 324 (12.3\%) & ``getting kinda bored of this'' (PID\_14)\\
Exploration & 163 (10.8\%) & 97 (12.1\%) & 41 (12.5\%) & 0 (0.0\%) & 0 (0.0\%) & 301 (11.4\%) & ``nothing in the leaves besides a monster'' (PID\_4)\\
Narrative & 92 (6.1\%) & 105 (13.1\%) & 85 (26.0\%) & 0 (0.0\%) & 3 (75.0\%) & 285 (10.8\%) & ``why is this weird the guy does't remember what happened or somthing? did i go back in time'' (PID\_8)\\
Progression & 163 (10.8\%) & 76 (9.5\%) & 14 (4.3\%) & 1 (33.3\%) & 0 (0.0\%) & 254 (9.6\%) & ``found the zero g cave and repaired the things'' (PID\_18)\\
Character & 117 (7.8\%) & 83 (10.4\%) & 48 (14.7\%) & 0 (0.0\%) & 1 (25.0\%) & 249 (9.4\%) & ``The first character feels really likeable due to their rude exteriour surrounding a caring interior'' (PID\_15)\\
Addressing 3rd Party & 170 (11.3\%) & 19 (2.4\%) & 1 (0.3\%) & 0 (0.0\%) & 0 (0.0\%) & 190 (7.2\%) & ``I turned on hardcore mode because i wanted to challenge myself'' (PID\_11)\\
Visuals & 48 (3.2\%) & 24 (3.0\%) & 18 (5.5\%) & 0 (0.0\%) & 0 (0.0\%) & 90 (3.4\%) & ``animations of characters makes the story more heartfelt and inviting to follow along'' (PID\_10)\\
UI/UX & 35 (2.3\%) & 41 (5.1\%) & 11 (3.4\%) & 0 (0.0\%) & 0 (0.0\%) & 87 (3.3\%) & ``this game is giving me a lot of suspence but i do also wish this game had a little more vareity'' (PID\_30)\\
Planning & 24 (1.6\%) & 33 (4.1\%) & 13 (4.0\%) & 0 (0.0\%) & 0 (0.0\%) & 70 (2.7\%) & ``okay so i have a bunch of things to do but ill start with finding the body'' (PID\_2)\\
Audio & 22 (1.5\%) & 13 (1.6\%) & 5 (1.5\%) & 0 (0.0\%) & 0 (0.0\%) & 40 (1.5\%) & ``I still like the music a lot. It really adds to the otherwise kind of plain surroundings'' (PID\_3)\\
Controls & 18 (1.2\%) & 10 (1.2\%) & 1 (0.3\%) & 0 (0.0\%) & 0 (0.0\%) & 29 (1.1\%) & ``now i have to deal with clanky controls too'' (PID\_28)\\
Social & 13 (0.9\%) & 6 (0.7\%) & 1 (0.3\%) & 0 (0.0\%) & 0 (0.0\%) & 20 (0.8\%) & ``i feel like [PID\_17's sibling] will enjoy this'' (PID\_17)\\
\midrule
\textbf{Total} & \textbf{1503 (57.0\%)} & \textbf{801 (30.4\%)} & \textbf{327 (12.4\%)} & \textbf{3 (0.1\%)} & \textbf{4 (0.2\%)} & \textbf{2638 (100.0\%)} & \\
\bottomrule
\end{tabular}
\end{table*}

\begin{table*}[!tp]
\centering
\caption{Annotation themes by archetype. Each cell shows the count and, in parentheses, the percentage of that group's theme codes; the Total column gives each theme's share of all 2,638 codes. An annotation could carry more than one theme. Narrative was the only theme whose share differed between Reacters and Reflecters when compared participant by participant.}
\label{tab:themes-by-archetype}
\Description{Counts and percentages of thirteen annotation themes for the Reacter, Reflecter, and Livestreamer groups. Mechanics is the most common theme overall and in each group, at 27.7, 27.9, and 23.5 percent respectively. Narrative makes up 16.6 percent of codes for Reflecters, compared with 5.1 percent for Reacters and 8.8 percent for Livestreamers. Group totals are 784, 1,055, and 799 codes.}
\small
\begin{tabular}{lrrrr}
\toprule
\textbf{Theme} & \textbf{Reacters} & \textbf{Reflecters} & \textbf{Livestreamers} & \textbf{Total} \\
\midrule
Mechanics & 217 (27.7\%) & 294 (27.9\%) & 188 (23.5\%) & 699 (26.5\%) \\
Affective & 133 (17.0\%) & 61 (5.8\%) & 130 (16.3\%) & 324 (12.3\%) \\
Exploration & 74 (9.4\%) & 109 (10.3\%) & 118 (14.8\%) & 301 (11.4\%) \\
Narrative & 40 (5.1\%) & 175 (16.6\%) & 70 (8.8\%) & 285 (10.8\%) \\
Progression & 94 (12.0\%) & 105 (10.0\%) & 55 (6.9\%) & 254 (9.6\%) \\
Character & 82 (10.5\%) & 129 (12.2\%) & 38 (4.8\%) & 249 (9.4\%) \\
Addressing 3rd Party & 72 (9.2\%) & 41 (3.9\%) & 77 (9.6\%) & 190 (7.2\%) \\
Visuals & 21 (2.7\%) & 35 (3.3\%) & 34 (4.3\%) & 90 (3.4\%) \\
UI/UX & 16 (2.0\%) & 46 (4.4\%) & 25 (3.1\%) & 87 (3.3\%) \\
Planning & 19 (2.4\%) & 28 (2.7\%) & 23 (2.9\%) & 70 (2.7\%) \\
Audio & 6 (0.8\%) & 27 (2.6\%) & 7 (0.9\%) & 40 (1.5\%) \\
Controls & 1 (0.1\%) & 5 (0.5\%) & 23 (2.9\%) & 29 (1.1\%) \\
Social & 9 (1.1\%) & 0 (0.0\%) & 11 (1.4\%) & 20 (0.8\%) \\
\midrule
Total & 784 (29.7\%) & 1055 (40.0\%) & 799 (30.3\%) & 2638 (100.0\%) \\
\bottomrule
\end{tabular}
\end{table*}

\begin{table*}[!tp]
\centering
\footnotesize
\caption{Example annotations by reflection level (R0--R4).}
\label{tab:examples-rcode}
\Description{Example in-game annotations illustrating each reflection level, with
participant ID and game noted. R0 examples are brief undeveloped reactions such as ``I
really liked that fight'' and ``super cosy little town.'' R1 examples give reasons for
actions or interpretations, such as choosing a dialogue option so a character does not
overshare. R2 examples link pieces of information or revise earlier thinking, such as
wondering whether the quantum moon is a previously encountered black hole, or explaining
a multi-step combat strategy. The R3 example describes a participant recognizing that an
in-game intelligence stat is teaching social cues applicable to real-life scenarios. R4
examples consider wider social issues: one contrasts the game's pervasive nuclear energy
with present-day energy use and possible futures, and another observes that a scene
reads as sexist while situating it in the game's 1997 release date.}
\begin{tabular}{@{}ll>{\raggedright\arraybackslash}p{330pt}@{}}
\toprule
\textbf{Level} & \textbf{PID} & \textbf{Example Annotation} \\
\midrule
R0 (description) & PID\_14 & I really liked that fight (Undertale) \\
 & PID\_4 & super cosy little town (Undertale) \\
 & PID\_15 & IM SOLOST ON WHERE TO GO caps (Spiritfarer) \\
\addlinespace
R1 (reflective description) & PID\_5 & must add an ominous or powerful effect to the atmoshphere (Disco Elysium) \\
 & PID\_10 & picked to change topic so max doesn't reveal anything by accident/overshare (Life is Strange) \\
 & PID\_17 & i think this is small enough to the point where i can  get out of my ship and explore it (Outer Wilds) \\
\addlinespace
R2 (dialogical) & PID\_8 & well that makes my goal a bit easier. i wonder if the quantum moon is that black hole from the first time i played (Outer Wilds) \\
 & PID\_28 & my strategy for the last boss was to spam potions with at least one character each like ``wave'' when my wait timers all finish (Final Fantasy VII) \\ 
 & PID\_23 & i did not expect the gravity to be so strong haha anyway the dude on the moon made me feel kinda sad as something about being part of somthing that was once very important makes me feel sad (Outer Wilds) \\
\addlinespace
R3 (transformative) & PID\_11 & ngl this intelligence stat is helping me learn social ques and tactics that will probably work in real life scenarios. If i didnt have that i probably woulndt be able to pick up on this world and how it works as fast as i did along with the people in it. (Disco Elysium) \\
\addlinespace
R4 (critical) & PID\_7 & A lot of nuclear energy being used, I see it is used on everything that uses energy. This contrasts with our world today and what could potentially be a future outcome. (Fallout 4) \\
 & PID\_19 & i knew it would be dangerous' soldier was trying to recruit her, she must be qualified enough for that. its kinda sexist but the game was made in 1997 so... makes sense(?) (Final Fantasy VII) \\
\bottomrule
\end{tabular}
\end{table*}

\end{document}